\documentclass[superscriptaddress,preprintnumbers,amssymb,nofootinbib]{revtex4-2}
\usepackage[T1]{fontenc}
\usepackage{lmodern}
\usepackage{microtype}
\usepackage{amsmath}
\usepackage{booktabs}
\usepackage{array}
\usepackage{float}
\usepackage{graphicx}
\usepackage{enumitem}
\usepackage{xcolor}
\usepackage[colorlinks=true,linkcolor=blue!50!black,urlcolor=blue!50!black,citecolor=blue!50!black]{hyperref}

\usepackage{ulem}

\setlist{itemsep=1pt,topsep=3pt}
\newcommand{\Ouu}{\mathcal{O}_{uu}^{3111}}
\newcommand{\Qq}{O_{Qq}^{3,1}}
\newcommand{\Dnn}{D_{\rm nn}}
\newcommand{\gsim}{\gtrsim}
\newcommand{\lsim}{\lesssim}
\graphicspath{{../paper/figures/}}

\definecolor{ao(english)}{rgb}{0.0, 0.5, 0.0}

\def\shr#1{{\color{red}{#1}}}

\def\gsim{\lower0.5ex\hbox{$\:\buildrel >\over\sim\:$}}
\def\lsim{\lower0.5ex\hbox{$\:\buildrel <\over\sim\:$}}

\def\be{\begin{equation}}
\def\ee{\end{equation}}
\def\bea{\begin{eqnarray}}
\def\eea{\end{eqnarray}}

\def\op{Q}

\begin{document}
\title{New bounds on flavor-changing $tqqq$ four-quark interactions from ATLAS single-top measurements}
\author{Shaouly Bar-Shalom}
\email{shaouly@physics.technion.ac.il, shaouly@gmail.com}
\affiliation{Physics Department, Technion--Institute of Technology, Haifa 3200003, Israel}
\author{Jose Wudka}
\email{jose.wudka@ucr.edu}
\affiliation{Physics Department, University of California, Riverside, CA 92521, USA}
\date{Draft, 17 December 2026}

\begin{abstract}
We reinterpret the recent ATLAS measurements of the Standard Model (SM) $t$-channel single-top production
 at $\sqrt s=13$ TeV with 140 fb$^{-1}$,
to constrain flavor-changing $tqqq$ four-quark contact interactions  of the top quark with three light quarks. Such new $tqqq$ contact interactions 
remain poorly constrained and may yield sizable tree-level contributions to single top-quark production in association with a light jet at the LHC, $pp \to tj , \bar t j$ 
 ($j$=light jet), which do not interfere with the SM. 
 We study the sensitivity and derive bounds on all vector 
 and scalar $tqqq$ operators with first-generation light quarks (17 independent structures)
 which contribute to $pp \to tj$ mainly through $uu\to tu$ and 
 $ud \to td$. 
 We emulate the ATLAS analyses, replacing their neural-network discriminant by a surrogate network, and validate this procedure against the published ATLAS results for a different four-quark operator.
 We find that the ATLAS measurements of the inclusive cross-sections $\sigma(tj)$ and $\sigma(\bar t j)$, their ratio $R_t = \sigma(tj)/\sigma(\bar t j)$ and the differential $tj$ and $\bar tj$ cross-sections, impose 95\% CL lower bounds of $\Lambda \gsim 1.5$--$4$ TeV on the scale of the $tqqq$ vector operators (11 different structures) and
of $\Lambda \gsim 1$--$2$ TeV on the scale of the $tqqq$ scalar operators (6 different structures). 
These bounds are robust: for two benchmark operators, alternative treatments of the signal efficiency and of the unfolding change them mostly upwards, so our nominal choice is conservative.
We then suggest a dedicated  selection (optimized for the new physics) on the same data set, without the SM-trained discriminant, that could reach a sensitivity (95\% CL) of up to 
$\Lambda \sim 10\,(4)$ TeV for the vector (scalar) operators.
To the best of our knowledge, this work provides the first comprehensive assessment of current and projected bounds on the full set of flavor-changing $tqqq$ interactions involving first-generation light quarks.
We, thus, encourage the experimental groups 
at the LHC to follow up on our dedicated selection. 
\end{abstract}

\maketitle

\flushbottom


\section{Introduction}
The flavor puzzle in the fermion sector - the hierarchical masses and mixings - is one of the least understood parts of the Standard Model (SM) and is one of the reasons why it is considered to be    a low-energy effective field theory (EFT), despite its remarkable successes over the past decades. 
One distinct property of the SM is the absence of flavor-changing neutral currents (FCNC) at tree-level and the GIM-suppression of these phenomena at the loop-level. 
Thus, a signal of FCNC at the multi-TeV scale would be unambiguous evidence for beyond the SM (BSM) physics; this is one of the primary focus of the ongoing experiments at the LHC and is one of the central drivers for next-generation particle colliders. 

Due to its high energy and luminosity, the LHC provides an excellent platform for both direct and indirect searches for BSM new physics (NP) at multi-TeV scales, particularly through FCNC processes. In this context, top-quark systems offer a particularly promising avenue: the exceptionally large mass of the top quark compared to all the other quarks, $m_t \gg m_q$, best manifests the SM flavor problem and potentially makes it a highly sensitive probe of new sources of flavor and CP violation in the underlying heavy theory \cite{ourreview,0409342,PDG2026}. 
Indeed, the feeblest signal of FCNC effects in the top-quark sector may be an indicator of new BSM physics; this has led, over the past several decades, to a growing interest in top FCNC effects and a  considerable theoretical as well as experimental effort in searching for top FCNC within specific popular BSM models, e.g.,  
studies of $t \to u$ and $t \to c$ transitions in top decays~\cite{FCtopdecay1,FCtopdecay2,FCtopdecay3,FCtopdecay4,FCtopdecay5,FCtopdecay6,Bar-Shalom:9703221,Bar-Shalom:9705365,Bar-Shalom:9708358,Bar-Shalom:9812518,FCtopdecay7,0102037,FCtopdecay8,t_to_cdecay_soni,t_to_c_Hou} and in top-quark production processes~\cite{FCtopprod1,FCtopprod2,FCtopprod3,FCtopprod4,Bar-Shalom:9605345,Bar-Shalom:9708357,FCtopprod5,eetc_soni1,eetc_soni2,eetc_Hou1}. 

In this paper, we explore the potential of single top production 
at the LHC to probe FC  multi-TeV NP effects, applying
the EFT approach to describe the TeV-scale effective FC interactions of the underlying heavy physics. 
Comprehensive EFT studies of various types of higher dimensional operators involving the top-quark field(s) and including FC top-quark transitions can be found in~\cite{1008.3562,Maltoni-global,Hartland:2019bjb,Durieux:2019rbz,SMEFTtop1,tZ3,SMEFTtop2,SMEFTtop3,Gudron2,SMEFTtop4,Ellis:2020unq,Ethier:2021bye,2503.11518,Gudron1,Gudron2,Bar-Shalom:2005.06457,Bar-Shalom:2101.05286,Tonero:2020zcy,Maltoni-global,topdecay1,1008.3562,topdecay3,topdecay2,Gottardo:2019lmv,Bar-Shalom:2111.13711,Bar-Shalom:2212.09433,Bar-Shalom:2305.07053,Bar-Shalom:2407.19021,2512.05857}. 
Indeed, single top-quark production at the LHC and at future high-energy colliders provides a promising window into the top-quark sector for BSM physics searches \cite{Bar-Shalom:9904365,Bar-Shalom:9905407,Gudron1,Gudron2,2012.05735,dEnterria:2016fpc,Degrande:2018fog,Maltoni-global,Hartland:2019bjb,Durieux:2019rbz,singletop1,tZgamma1,SMEFTtop1,tZ3,SMEFTtop2,SMEFTtop3,SMEFTtop4,Zhang:2016omx,tH1,tH2,tH3,tH4,tH5,tH6,tH7,tH8,tZ1,tZ2,tZ4,tZ5,tZ6,tZ7,tZ8-trilepton,tZ9-trilepton,tgamma1,tZEFT-decay1,tZprime,1906.04573,1906.04884,Bar-Shalom:2005.06457,Bar-Shalom:2101.05286,Jose_thj,Bar-Shalom:2111.13711,2302.01143,Bar-Shalom:2212.09433,Jueid:2024nbv,Corcella:2025idg,2604.13562,Bar-Shalom:2607.09856}, since the $1/\Lambda$ suppression expected from the heavy NP scale $\Lambda$ can 
partly bypass in such processes.  
In particular, we will study FC four-quark operators with one top quark and three light quarks, i.e., $tqqq$ contact terms where $q$ is an up or down quark of the 1st generation. Operators of this type 
are poorly tested; we are not aware of a dedicated search or a bound on such operators. As an test study, we will focus on two types of $tqqq$ FCNC  interactions: vector $(\bar{t}_{R} \gamma_{\mu} u_{R}) (\bar{u}_{R} \gamma^{\mu} u_{R})$ and scalar $(\bar{t}_{L}  u_{R}) (\bar{d}_{L} d_{R})$ contact terms, which  
can have a different origin in the underlying heavy theory and can mediate single top plus light jet production at the LHC, $pp \to tj, \bar t j$ ($j=$light jet). 

The inclusive cross sections of $pp \to tj$ and $pp \to \bar tj$ and their ratio, $\sigma(tj)$, $\sigma(\bar t j)$ and $R_t=\sigma(tj)/\sigma(\bar tj)$, were measured at $\sqrt{s}=13\,$TeV by ATLAS \cite{ATLAS2024} and CMS \cite{CMS2019}, see Table~\ref{tab:meas}.
Both ATLAS and CMS aimed at measuring the $t$-channel SM cross-section (i.e., mediated by $ub \to td$ at the parton level), so that their acceptance and selection criteria were designed accordingly. 
ATLAS had also reported recently a measurement of the differential $tj$ and $\bar t j$ cross-sections \cite{ATLAS2026}. 

In this work we will use the more recent and more precise ATLAS measurements in \cite{ATLAS2024,ATLAS2026}, which use the full Run 2 data and share the same event selection, to 
constrain the vector and scalar $tqqq$ four-fermion interactions mentioned above. In particular, we reinterpret both measurements, examine how the $tj$ observables (i.e., the inclusive and the differential cross-sections as well as their ratio $R_t$) are affected by the new $tqqq$ interactions, derive the bounds that these measurements currently put on these operators, and estimate how much a selection designed specifically for this type of NP could improve them.  
\begin{table}[H]
\centering
\caption{Measured $t$-channel single-top cross-sections and their ratio at $\sqrt{s}=13$ TeV.}\label{tab:meas}
\begin{tabular}{lcc}
\toprule
Observable & ATLAS, $140\,\mathrm{fb}^{-1}$ & CMS, $35.9\,\mathrm{fb}^{-1}$\\
\midrule
$\sigma(tj)$ & $137\pm8\ \mathrm{pb}$ & $130\pm1_{\rm stat}\pm19_{\rm syst}\ \mathrm{pb}$\\
$\sigma(\bar t j)$ & $84^{+6}_{-5}\ \mathrm{pb}$ & $77\pm1_{\rm stat}\pm12_{\rm syst}\ \mathrm{pb}$\\
$R_t=\sigma(tj)/\sigma(\bar t j)$ & $1.636^{+0.036}_{-0.034}$ & $1.68\pm0.02_{\rm stat}\pm0.05_{\rm syst}$\\
\bottomrule
\end{tabular}
\end{table}

The paper is organized as follows: in Sections \ref{sec:op} and \ref{sec:sim} we present the theoretical framework and simulation setup, respectively. In \ref{sec:atlas} we describe our reinterpretation of the ATLAS measurements, and in Section \ref{sec:res} we present the corresponding results for two representative NP operators. Section \ref{sec:opt} is devoted to a dedicated analysis optimized for flavor-changing $tqqq$ four-quark interactions, while Section \ref{sec:summary} summarizes our main findings. Further details of our analysis are provided in Appendices \ref{app:samples}-\ref{app:stress} and the complete set of our results is collected in Appendix \ref{app:allopts}.


\section{Theoretical framework}\label{sec:op}

Assuming that the NP is too heavy to be directly produced, we adopt the EFT approach,
where the heavy degrees of freedom of the underlying high-energy theory are integrated out.
In this case, the SM Lagrangian is augmented by a series of higher dimensional gauge-invariant effective operators, $\op_i^{(n)}$, involving the interactions of the SM light fields and suppressed by inverse powers of the NP scale $\Lambda$~\cite{EFT1,EFT2,EFT3,EFT4,EFT5,EFT6}:
\begin{eqnarray}
{\cal L} = {\cal L}_{SM} + \sum_{n=5}^\infty
\frac{1}{\Lambda^{n-4}} \sum_i C_i \op_i^{(n)} \label{eq:EFT1}~,
\end{eqnarray}
where $n$ denotes the mass dimension of the operators. The (Wilson) coefficients $C_i$ depend on the details and dynamics of the underlying NP and, therefore,  they parameterize all possible weakly-interacting and decoupling types of underlying interactions of the heavy degrees of freedom.
Assuming that the heavy NP is decoupling and weakly-coupled, one can further divide the higher-dimension effective 
operators into those that can be potentially generated at tree-level (PTG) and those that are necessarily loop generated (LG) in the 
underlying heavy theory \cite{EFT3}. The dominating NP effects are then expected to be generated by the contributing PTG operators with the lowest dimension (smallest $n$).  It is expected that  $C_i \sim {\cal O}(1)$ for the PTG operators (for favorable types of NP), and  $C_i \sim 1/(4\pi)^2$ for all LG operators; the effects of LG operators are thus a priori suppressed by a loop factor and are, therefore, expected to be subleading at lower energies (i.e., $E < \Lambda$). 

In this work we will be interested in the subset of dimension-six operators which contain 
the FC $tqqq$ contact interactions, and their effect on the single top $+$ light jet production at the LHC, $pp \to tj,\bar tj$. In the SMEFT framework  \cite{EFT1,EFT2,EFT3,EFT4}, using the notation from \cite{EFT1},
there are 11 four-quark operators that can potentially contribute to  $pp \to tj,\bar tj$:
\begin{align}
\mathcal{O}_{qq}^{(1)\,prst}
&=
(\bar q_p \gamma_\mu q_r)
(\bar q_s \gamma^\mu q_t), \label{eq:O1}
\\[4pt]
\mathcal{O}_{qq}^{(3)\,prst}
&=
(\bar q_p \gamma_\mu \tau^I q_r)
(\bar q_s \gamma^\mu \tau^I q_t),\label{O2}
\\[4pt]
\mathcal{O}_{uu}^{prst}
&=
(\bar u_p \gamma_\mu u_r)
(\bar u_s \gamma^\mu u_t), \label{O3}
\\[4pt]
\mathcal{O}_{qu}^{(1)\,prst}
&=
(\bar q_p \gamma_\mu q_r)
(\bar u_s \gamma^\mu u_t), \label{O4}
\\[4pt]
\mathcal{O}_{qu}^{(8)\,prst}
&=
(\bar q_p \gamma_\mu T^A q_r)
(\bar u_s \gamma^\mu T^A u_t), \label{O5}
\\[4pt]
\mathcal{O}_{qd}^{(1)\,prst}
&=
(\bar q_p \gamma_\mu q_r)
(\bar d_s \gamma^\mu d_t), \label{O6}
\\[4pt]
\mathcal{O}_{qd}^{(8)\,prst}
&=
(\bar q_p \gamma_\mu T^A q_r)
(\bar d_s \gamma^\mu T^A d_t), \label{O7}
\\[4pt]
\mathcal{O}_{ud}^{(1)\,prst}
&=
(\bar u_p \gamma_\mu u_r)
(\bar d_s \gamma^\mu d_t), \label{O8}
\\[4pt]
\mathcal{O}_{ud}^{(8)\,prst}
&=
(\bar u_p \gamma_\mu T^A u_r)
(\bar d_s \gamma^\mu T^A d_t), \label{O9}
\\[4pt]
\mathcal{O}_{quqd}^{(1)\,prst}
&=
(\bar q_p^{\,j} u_r)
\epsilon_{jk}
(\bar q_s^{\,k} d_t), \label{O10}
\\[4pt]
\mathcal{O}_{quqd}^{(8)\,prst}
&=
(\bar q_p^{\,j} T^A u_r)
\epsilon_{jk}
(\bar q_s^{\,k} T^A d_t), \label{eq:O11}
\end{align}
where $q$ are the left-handed quark doublets, $u$ and $d$ the right-handed up- and down-type quarks, $p,r,s,t$ flavor indices, $j,k$ SU(2) indices with $\epsilon_{12}=+1$, $\tau^I$ the Pauli matrices and $T^A=\lambda^A/2$ the color generators. 

Among the operators introduced above, we focus on the FC $tqqq$ four-fermion interactions that can mediate the single-top production processes of interest, $pp \to tj,\bar t j$. Collecting all terms involving a single top quark (with the corresponding top antiquark contributions contained in the Hermitian conjugate terms), the operators in Eqs.~(\ref{eq:O1})-(\ref{eq:O11}) give rise to the following dimension-six FC $tqqq$ Lagrangian:
%
\begin{align}
\mathcal L_{tqqq}=\frac{1}{\Lambda^2}
\sum_{X,Y=L,R} & \Big\{ V^{qq}_{XY}\,(\bar t_X\gamma^\mu u_X)(\bar q_Y\gamma_\mu q_Y)+V^{\prime}_{XY}\,(\bar t_X\gamma^\mu d_X)(\bar d_Y\gamma_\mu u_Y)
+\tilde V^{qq}_{XY}\,(\bar t_X\gamma^\mu T^A u_X)(\bar q_Y\gamma_\mu T^A q_Y)
\nonumber\\
+&S_{XY}\,(\bar t_X  u_Y)(\bar d_X d_Y)
+S'_{XY}\,(\bar t_X d_Y)(\bar d_X u_Y) 
\nonumber \\
+& \tilde S_{XY}\,(\bar t_X T^A u_Y)(\bar d_X T^A d_Y) + \tilde S'_{XY}\,(\bar t_X T^A d_Y)(\bar d_X T^A u_Y) \Big\} +{\rm h.c.}
\label{eq:general1}
\end{align}
where the couplings $V_{XY}^{qq}$ ($qq=uu$ or $dd$) and $S_{XY}$ multiply vector and scalar structures, respectively (for the scalar operators it is understood that $X\not= Y$),
a tilde denotes a color-octet structure,\footnote{Using color and Lorentz Fierz transformations one can show that some of the $\tilde V$ terms are redundant; specifically, those where $t$ and $q$ have the same chirality, 
%
%
and those where their chiralities are opposite and $q=d$. 
In particular,
$$ (\bar t_R\gamma^\mu T^A u_R)(\bar d_R\gamma_\mu T^A d_R) = - \frac16 (\bar t_R\gamma^\mu  u_R)(\bar d_R\gamma_\mu   d_R) + \frac12 (\bar t_R\gamma^\mu  d_R)(\bar d_R\gamma_\mu   u_R) $$
so the $\tilde V_{RR}^{dd}$ term is redundant as far as $ {\cal L}_{tqqq}$ is concerned, since both terms on the right appear elsewhere; but {\em it is not} irrelevant when the NP is described using the SMEFT operators since the second term on the right is not generated.
The $\tilde S$ terms can also be eliminated using a Fierz transformation but at the price of introducing operators of the form $ (\bar t \sigma_{\mu\nu} d)(\bar d \sigma^{\mu\nu} u)$.} and a prime a ``charged'' structure $(\bar t\,d)(\bar d\,u)$, in which the top quark couples to a $d$ quark. 

The dimension 6 SMEFT operators in Eqs.~(\ref{eq:O1})-(\ref{eq:O11}) generate only a subset of the vector and scalar $tqqq$ structures in Eq.~(\ref{eq:general1}). For example, among the charged vector interactions, only $V_{LL}^{\prime}$ is generated. 
%
In Table~\ref{tab:match} we list the complete matching of the NP Lagrangian terms in Eq.~(\ref{eq:general1}) to the SMEFT coefficients. In each row, we also write the FC single $b$-quark four-fermion terms which are the SU(2) partners of the top structure in the row (i.e., obtained by $t_L\to b_L$ and $u_L\leftrightarrow d_L$ in the doublets, with a minus sign for the scalar structures from $\epsilon_{jk}$). 
Several important points regarding Table~\ref{tab:match} are worth highlighting:
\begin{itemize}
\item The matching of the $V_{LL}^{uu}$, $V_{LL}^{dd}$, $V_{LL}^{du}$ and $V_{RR}^{uu}$ to the SMEFT coefficients in the SMEFTsim model implementation, yields spurious factors of 2 or 4 (see rows 1-4 in Table~\ref{tab:match}), due to intrinsic symmetry properties of the effective operators. For example, it is apparent that $\mathcal{O}_{uu}^{prst} = \mathcal{O}_{uu}^{stpr}$, so that, the 1311 and 1113 terms should not be counted separately (note that for the scalar term no such factor arises, since $\mathcal{O}_{quqd}^{(1)\,3111}$, $\mathcal{O}_{quqd}^{(1)\,1131}$ and $\mathcal{O}_{quqd}^{(1)\,1131}$ are different operators). Yet the  SMEFTsim model implementation of \cite{SMEFTsim1,SMEFTsim2} in MadGraph (see below) unfortunately does not remove such redundant terms and counts these operators separately; this generates a spurious factor of 2, leading to a bound on $ \Lambda$ that is stronger by a factor of $\sqrt{2}$. The bounds that we present below are obtained without this double counting; this is a more intuitive implementation for the UV matching of the underlying heavy physics to the TeV-scale operators.
\item More importantly, because of gauge invariance, some effective operators contribute to more than one term in Eq. \eqref{eq:general1}. For example, the vector operator $\mathcal{O}_{qu}^{(1)1131}$ contributes to the $V_{RL}^{uu}$ and $V_{RL}^{dd}$ terms
(which do not have SU(2) $bqqq$ partners); the precise correspondences are given in Table \ref{tab:match}. 
All the results presented below are obtained by adding the SMEFT operators in the Lagrangian, and not by including ${\cal L}_{tqqq}$ (Eq. \eqref{eq:general1}), so these correlations are automatically taken into account.
\item Structures with a right-handed top quark, which comes from the SU(2) singlet $u_3=t_R$, have no $b$ partner, e.g., $V_{RR}^{uu}$. These FC $tqqq$ four-fermion interactions 
    are unique to FC top physics and do not affect $b$-decays; they cannot be constrained from $B$-physics at tree level .  
%
\item The FCNC structures do not interfere with the SM since the SM has no FCNC amplitude. Also, the interference of the SM amplitude with the FC charged currents in Table~\ref{tab:match} (i.e., $ud \to td$), 
e.g., the $S_{LR}^{uu}$ term, is negligible since it is proportional to $V_{td}\, m_u m_d$. 
\end{itemize}

\begin{table}[h]
\centering\small
\caption{Couplings in the NP Lagrangian in Eq.~(\ref{eq:general1}) in terms of the SMEFT coefficients in the  SMEFTsim model implementation (see discussion above). The last column gives, when present, the four-quark SU(2) partner with a $b$ quark generated by the corresponding SMEFT operator. 
}\label{tab:match}
\begin{tabular}{llll}
\toprule
Coefficient & $tqqq$ structure & SMEFT coefficients & $bqqq$ structure \\
\midrule
$V^{uu}_{LL}$ & $(\bar t_L\gamma^\mu u_L)(\bar u_L\gamma_\mu u_L)$ & $2C_{qq}^{(1)\,3111}+2C_{qq}^{(3)\,3111}$ & $(\bar b_L\gamma^\mu d_L)(\bar d_L\gamma_\mu d_L)$ \\
$V^{dd}_{LL}$ & $(\bar t_L\gamma^\mu u_L)(\bar d_L\gamma_\mu d_L)$ & $2C_{qq}^{(1)\,3111}-2C_{qq}^{(3)\,3111}$ & $(\bar b_L\gamma^\mu d_L)(\bar u_L\gamma_\mu u_L)$ \\
$V^{\prime}_{LL}$ & $(\bar t_L\gamma^\mu d_L)(\bar d_L\gamma_\mu u_L)$ & $4C_{qq}^{(3)\,3111}$ & $(\bar b_L\gamma^\mu u_L)(\bar u_L\gamma_\mu d_L)$ \\
$V^{uu}_{RR}$ & $(\bar t_R\gamma^\mu u_R)(\bar u_R\gamma_\mu u_R)$ & $2C_{uu}^{3111}$ & --- \\
$V^{uu}_{LR}$ & $(\bar t_L\gamma^\mu u_L)(\bar u_R\gamma_\mu u_R)$ & $C_{qu}^{(1)\,3111}$ & $(\bar b_L\gamma^\mu d_L)(\bar u_R\gamma_\mu u_R)$ \\
$V^{uu}_{RL}$ & $(\bar t_R\gamma^\mu u_R)(\bar u_L\gamma_\mu u_L)$ & $C_{qu}^{(1)\,1131}$ & --- \\
$V^{dd}_{RL}$ & $(\bar t_R\gamma^\mu u_R)(\bar d_L\gamma_\mu d_L)$ & $C_{qu}^{(1)\,1131}$ & --- \\
$V^{dd}_{LR}$ & $(\bar t_L\gamma^\mu u_L)(\bar d_R\gamma_\mu d_R)$ & $C_{qd}^{(1)\,3111}$ & $(\bar b_L\gamma^\mu d_L)(\bar d_R\gamma_\mu d_R)$ \\
$V^{dd}_{RR}$ & $(\bar t_R\gamma^\mu u_R)(\bar d_R\gamma_\mu d_R)$ & $C_{ud}^{(1)\,3111}$ & --- \\
\midrule
$\tilde V^{uu}_{LR}$ & $(\bar t_L\gamma^\mu T^Au_L)(\bar u_R\gamma_\mu T^Au_R)$ & $C_{qu}^{(8)\,3111}$ & $(\bar b_L\gamma^\mu T^Ad_L)(\bar u_R\gamma_\mu T^Au_R)$ \\
$\tilde V^{uu}_{RL}$ & $(\bar t_R\gamma^\mu T^Au_R)(\bar u_L\gamma_\mu T^Au_L)$ & $C_{qu}^{(8)\,1131}$ & --- \\
$\tilde V^{dd}_{RL}$ & $(\bar t_R\gamma^\mu T^Au_R)(\bar d_L\gamma_\mu T^Ad_L)$ & $C_{qu}^{(8)\,1131}$ & --- \\
$\tilde V^{dd}_{LR}$ & $(\bar t_L\gamma^\mu T^Au_L)(\bar d_R\gamma_\mu T^Ad_R)$ & $C_{qd}^{(8)\,3111}$ & $(\bar b_L\gamma^\mu T^Ad_L)(\bar d_R\gamma_\mu T^Ad_R)$ \\
$\tilde V^{dd}_{RR}$ & $(\bar t_R\gamma^\mu T^Au_R)(\bar d_R\gamma_\mu T^Ad_R)$ & $C_{ud}^{(8)\,3111}$ & --- \\
\midrule
$S_{LR}$ & $(\bar t_L u_R)(\bar d_L d_R)$ & $C_{quqd}^{(1)\,3111}$ & $-(\bar b_L u_R)(\bar u_L d_R)$ \\
$S_{RL}$ & $(\bar t_R u_L)(\bar d_R d_L)$ & $\big(C_{quqd}^{(1)\,1311}\big)^*$ & --- \\
$S'_{RL}$ & $(\bar t_R d_L)(\bar d_R u_L)$ & $-\big(C_{quqd}^{(1)\,1311}\big)^*$ & --- \\
$S'_{LR}$ & $(\bar t_L d_R)(\bar d_L u_R)$ & $-C_{quqd}^{(1)\,1131}$ & $-(\bar b_L d_R)(\bar u_L u_R)$ \\
$\tilde S_{LR}$ & $(\bar t_L T^Au_R)(\bar d_L T^Ad_R)$ & $C_{quqd}^{(8)\,3111}$ & $-(\bar b_L T^Au_R)(\bar u_L T^Ad_R)$ \\
$\tilde S_{RL}$ & $(\bar t_R T^Au_L)(\bar d_R T^Ad_L)$ & $\big(C_{quqd}^{(8)\,1311}\big)^*$ & --- \\
$\tilde S'_{RL}$ & $(\bar t_R T^Ad_L)(\bar d_R T^Au_L)$ & $-\big(C_{quqd}^{(8)\,1311}\big)^*$ & --- \\
$\tilde S'_{LR}$ & $(\bar t_L T^Ad_R)(\bar d_L T^Au_R)$ & $-C_{quqd}^{(8)\,1131}$ & $-(\bar b_L T^Ad_R)(\bar u_L T^Au_R)$ \\
\bottomrule
\end{tabular}
\end{table}

We will investigate the sensitivity of the ATLAS single-top measurements to all NP contributions listed in Table~\ref{tab:match}, considering the effects of a single operator at a time. 
While results for all operators will be presented in the summary, we restrict the detailed discussion of our analysis to two representative interactions: the vector $V_{RR}^{uu}$ and the scalar $S_{LR}$ interactions, 
\begin{equation}
\mathcal L_{\rm NP}=\frac{V_{RR}^{uu}}{\Lambda_V^2}\,(\bar{t}_{R} \gamma_{\mu} u_{R}) (\bar{u}_{R} \gamma^{\mu} u_{R})+
\frac{S_{LR}}{\Lambda_S^2}\,(\bar{t}_{L}  u_{R}) (\bar{d}_{L} d_{R}) + {\rm h.c.} ~, \label{eq:lag}
\end{equation}
which correspond {\em exclusively} to the operators $\mathcal{O}_{uu}^{3111}$ and $\mathcal{O}_{quqd}^{(1) 3111}$, respectively, where the vector and scalar NP scales, $\Lambda_V$ and $\Lambda_S$, are denoted separately, since they represent different types 
of underlying heavy physics and are, therefore, not necessarily the same. Our results for the rest of the operators will be given in the summary.  

Note that the FCNC $V_{RR}^{uu}$ interaction can be generated e.g., by an exchange of 
a heavy SU(2)-singlet vector boson, while the $S_{LR}$ term can be due to e.g., a heavy Higgs-like SU(2) scalar doublet. 
These FCNC vector and scalar contact terms can drive at tree-level the following single-top 
parton-level processes at the LHC \cite{1008.3562}
\begin{eqnarray}
V_{RR} &:& ~~~ uu\to tu ~,~ u\bar u\to t\bar u ~, \label{top_channels_VRR} \\
S_{LR} &:& ~~~ ud\to td ~,~ u\bar d\to t\bar d ~,~ d \bar d \to t \bar u~, \label{top_channels_SLR} 
\end{eqnarray}
and also the charge-conjugate processes for the $\bar t j$ signal. We note that the channels 
$uu \to tu$ and $ud \to td$ are by far the dominant ones, due to valence content of $u,d$ quarks in the proton.

\section{Simulation setup}\label{sec:sim}
Signal events were generated at leading order with MadGraph5\_aMC@NLO 3.7.3 \cite{MG5} and with the SMEFTsim 3.0.2 \cite{SMEFTsim1,SMEFTsim2} implementation for the EFT model. We used 
the NNPDF3.0 PDF set \cite{NNPDF30} and MadSpin \cite{MadSpin} for the top-quark decay. Events were showered with Pythia 8.317 \cite{Pythia} with the A14 tune \cite{A14}, and the detector response was simulated with Delphes 3.5.1 \cite{Delphes} with a card adapted to the ATLAS selection. The SM $t$-channel events were generated at NLO with MC@NLO \cite{MCatNLO} in the 5-flavour scheme and at LO in the 4-flavour scheme. 
The background from $t\bar t$, $tW$ and $W$+jets were generated at LO. 
To reduce the statistical uncertainty of the simulation at the high energy regime, 
the event samples were divided into slices in $p_T(t)$, $m_{t\bar t}$ or $H_T=\sum_i p_T(i)$, where the sum runs over the final-state quarks and gluons (over the reconstructed jets for $H_T$(jets) at the detector level), and combined. 
The samples and the comparison with the ATLAS yields are given in Appendix~\ref{app:samples}.

The NP signal was computed at LO (that is, without QCD corrections). We note that higher-order QCD corrections, which are not available for the operators of our interest, would rescale the bounds on $\Lambda$ by 
$k_{\rm NLO}^{1/4}$, where $k_{\rm NLO}$ is the corresponding $K$-factor, i.e., the ratio of the NLO to the LO signal yield.
Such corrections may either increase or suppress the LO signal prediction; 
e.g., a correction of 20–-40\% to the signal rate would translate into a 5–-9\% enhancement or reduction in the sensitivity to the NP scale\footnote{Note that since the LO cross-section is of order $\alpha_s^0$, 
its scale variation arises solely from the factorization-scale dependence of the PDFs and it  does not represent this effect.}.

\section{Reinterpretation  of the ATLAS measurements}\label{sec:atlas}
ATLAS recently measured  the inclusive \cite{ATLAS2024} and differential  \cite{ATLAS2026} cross-section
of single top quarks and top antiquarks at the LHC at a center-of-mass (CM) energy of
$13$ TeV, using an integrated luminosity of $140$ fb$^{-1}$. In both ATLAS analyses
the focus was on the SM $t$-channel exchange of a
virtual $W$ and so the selection and acceptance cuts were designed accordingly. 
In particular, both analyses used the same selection criteria,\footnote{The 2026 analysis \cite{ATLAS2026} described the selection and  acceptance cuts as ``almost identical'' to that of the 2024 analysis \cite{ATLAS2024}.} which includes
exactly one lepton, exactly two jets, exactly one $b$-tagged jet, and requirements on $E_T^{\rm miss}$, $m_T(W)$, $p_T(\ell)$ and $m(\ell b)$; Table~\ref{tab:cuts} summarized 
the main requirements of the signal region (SR) that were applied to the Delphes events, for both the ``acceptance ratio'' and the ``template fit'' methods (see below), 
as follows: 
\begin{itemize}
\item Electrons are required to have $|\eta|<2.47$, excluding $1.37<|\eta|<1.52$, and to be isolated, with less than 12\% of their $p_T$ carried by other particles within $\Delta R<0.5$. Muons are required to have $|\eta|<2.5$. 
\item Jets are reconstructed with the anti-$k_t$ algorithm with $R=0.4$. 
Overlaps are removed in two steps: first, a jet within $\Delta R<0.2$ of an electron is discarded, since it is the electron itself reconstructed as a jet; then an electron or muon within $\Delta R<0.4$ of a remaining jet is discarded, since it most likely comes from a hadron decay inside the jet. 
\item Exactly one lepton with $p_T>28$ GeV and no additional lepton with $p_T>10$ GeV (a $10$ GeV veto on other leptons).
\item The ``DL1r'' 60\% working point for the $b$-tagging efficiency (of Table~\ref{tab:cuts})
 is emulated with flat efficiencies of 60\% for b jets, 3.5\% for c jets and 0.07\% for 
 light jets, for $|\eta|<2.5$.  
\item An event is rejected if it contains a jet with $2.3<|\eta|<4.5$ and $30<p_T<35$ GeV (the forward-jet requirement of Table~\ref{tab:cuts}).
\item The following efficiencies are applied as event weights: for electrons, 0.80 (identification) and 0.96 (trigger); for muons, 0.97 (identification), 0.87 (isolation), and a trigger efficiency of 0.70 for $|\eta|<1.05$ and 0.87 otherwise. The trigger efficiencies are not given in Ref.~\cite{ATLAS2024}, and we take typical Run~2 values.
\item Jets with $p_T<60$ GeV are kept with the JVT (fJVT) efficiency of 0.92 (0.85) for $|\eta|<2.4$ ($>2.5$), and the jets are counted for each combination of kept and removed jets, with the corresponding probability.
\end{itemize}
 \begin{table}[H]
\centering\small
\caption{Main selection requirements of the signal region (SR) in the 2024 and 2026 ATLAS analyses.}\label{tab:cuts}
\begin{tabular}{lcc}
\toprule
Requirement & 2024 \cite{ATLAS2024} & 2026 \cite{ATLAS2026} \\
\midrule
Charged lepton & exactly one, $p_T>28$ GeV & same \\
Jets & exactly two, $p_T>30$ GeV, $|\eta|<4.5$ & same \\
$b$-tagging & exactly one, $|\eta|<2.5$, DL1r 60\% & same \\
Forward jets, $|\eta|>2.3$ & $p_T>35$ GeV & same \\
$E_T^{\rm miss}$, $m_T(W)$ & $>30$ GeV, $>50$ GeV & same \\
$p_T(\ell)$ against $\Delta\phi(j_1,\ell)$ & $>40\,{\rm GeV}\cdot|\Delta\phi|/\pi$ & same \\
$m(\ell b)$ & $<160$ GeV & same \\
$\Dnn$ & all values, fitted & $>0.93$ \\
\bottomrule
\end{tabular}
\end{table}

The events were further separated by the charge of the lepton from the top decay 
$t \to bW \to b \ell \nu_\ell$, so that the SR requires $\ell^+$ for the $tj$ final state 
and $\ell^-$ for $\bar tj$ one. 
Also, a neural network (NN) with 17 inputs was used to give a discriminant, $\Dnn$, 
which was trained to separate SM $t$-channel events from the background. 
The 2024 and 2026 analyses differ in the use of $\Dnn$ and in the following observables:
\begin{itemize}
\item \textbf{2024 analysis:} A fit of the full $\Dnn$ distribution gave $\sigma(tj)=137\pm8$ pb, $\sigma(\bar tj)=84^{+6}_{-5}$ pb and $R_t=1.636^{+0.036}_{-0.034}$ \cite{ATLAS2024}, whereas the predicted cross-sections (at NNLO in QCD), which were used to normalise the simulated event samples, are 
 $134.2\pm2.2$ pb and $80.0\pm1.6$ pb.
\item \textbf{2026 analysis:} The requirement $\Dnn>0.93$ was applied, giving $S/B\approx6$ ($\ell^+$) and $S/B\approx4$ ($\ell^-$) and the spectra were unfolded to parton level with four D'Agostini iterations\footnote{The D'Agostini iterations are the steps of the iterative Bayesian unfolding method of Ref.~\cite{DAgostini}, which ATLAS uses to turn the measured detector-level $p_T(t)$ distribution into the parton-level cross-section.} and a shadow bin of $500-2000$ GeV, giving $d\sigma/dp_T(t)$ and $d\sigma/dp_T(\bar t)$ in eight bins up to $500$ GeV, and their ratio \cite{ATLAS2026}. The covariance matrices, migration matrices and efficiencies were published in \cite{HEPData2026}.
\end{itemize}

 The reinterpretation of the ATLAS analysis was done in two ways,  which we label "acceptance ratio" and "template fit" (and describe in more detail in Sections \ref{sec:AR} and \ref{sec:TF} below): 
\begin{itemize}
\item \textbf{Acceptance ratio:} this is our simplified way for determining  
the NP shift in the single top cross-sections ($\Delta\sigma_{\rm NP}^{t,\bar t}$, see below), by 
counting events that pass the SR selection and treating them 
as extra $tj$ and $\bar tj$ events which are converted to a 
cross-section with the SM acceptance.
\item \textbf{Template fit:} this is 
an attempt to extract $\Delta\sigma_{\rm NP}^{t,\bar t}$ by emulating the ATLAS analysis.  
\end{itemize} 

\subsection{The acceptance ratio  \label{sec:AR}} 
We define the effective (dimensionless) ``strength'' of the NP 
(represented by a dim.6 effective operator with a Wilson coefficient $C$ and scale $\Lambda$, see Eq.~\eqref{eq:EFT1}):
\begin{equation}
\mu=\left| \frac{C}{(\Lambda/1 ~ {\rm TeV})^2} \right|^2 ~,\label{eq:mu}
\end{equation}
and the shift that the NP would induce in the measured cross-sections 
$\sigma(tj)$  to be (the corresponding quantities for $\sigma(\bar t j)$ are denoted with  
$t \to \bar t$)
\begin{equation}
\Delta\sigma_{\rm NP}^{t}=r_{\rm acc}^tK_{\rm opt}^t\,\mu  ~,\label{eq:shift}
\end{equation}
where $K_{\rm opt}^t$ is the ``scaled'' cross-section of the operator at $C/\Lambda^2=1$ TeV$^{-2}$ and
\begin{equation}
r_{\rm acc}^t \equiv \frac{\varepsilon_{\rm NP}(tj)}{\varepsilon_{\rm SM}(tj)}   ~,\label{eq:racc}
\end{equation}
is the acceptance ratio. 
In particular, we define $\varepsilon_{\rm NP}$ ($\varepsilon_{\rm SM}$) to be the fraction of the produced NP (SM) events
with a leptonic $W$ decay (i.e., after the top decay: $t \to b W \to b \ell \nu_\ell$) that pass the selection of the SR of the corresponding lepton charge, including detector effects.

For the ratio $R_t=\sigma(tj)/\sigma(\bar tj)$, the analogue of $\Delta\sigma_{\rm NP}$ is the shift of the ratio, $\Delta R_{\rm NP}=R_t(\mu)-R_t^{\rm SM}$, obtained from the shifts of the two cross-sections:
\begin{equation}
R_t(\mu)=\frac{\sigma_{\rm SM}(tj)+a_t\,\mu}{\sigma_{\rm SM}(\bar tj)+a_{\bar t}\,\mu}~,\label{eq:Rtmu}
\end{equation}
where $a_t= r_{\rm acc}^tK_{\rm opt}^t$ and $a_{\bar t}=r_{\rm acc}^{\bar t} K_{\rm opt}^{\bar t}$ are the shifts per unit $\mu$ of Eq.~\eqref{eq:shift} for $\sigma(tj)$ and $\sigma(\bar tj)$, respectively, and $R_t^{\rm SM}=\sigma_{\rm SM}(tj)/\sigma_{\rm SM}(\bar tj)$. Linearising around the SM gives
\begin{equation}
\Delta R_{\rm NP}\simeq a_R\,\mu~,\qquad a_R=\frac{a_t-R_t^{\rm SM}a_{\bar t}}{\sigma_{\rm SM}(\bar tj)}=R_t^{\rm SM}\left(\frac{a_t}{\sigma_{\rm SM}(tj)}-\frac{a_{\bar t}}{\sigma_{\rm SM}(\bar tj)}\right)~.\label{eq:aR}
\end{equation}
Note that the second term in the parenthesis arises because the NP also increases $\sigma(\bar tj)$, which is the denominator of $R_t$; it thus reduces the relative shift per unit $\mu$ for $R_t$, e.g.,  for the vector $V_{RR}^{uu}$ case, from 0.82 for $\sigma(tj)$ to 0.61 for $R_t$ (see discussion at the end of Section~\ref{sec:res2024}).

 \subsection{The template fit \label{sec:TF}} 
 
The acceptance-ratio method counts every NP event that passes the SR selection as an SM $tj$ event. ATLAS, however, does not extract $\sigma(tj)$ from an event count, but from a fit of the $\Dnn$ distribution in the SR. In such a fit, the contribution of a NP event to the measured $\sigma(tj)$ depends on its value of $\Dnn$: an event in the $tj$-like bins at high $\Dnn$ is attributed to $tj$, whereas an event in the background-like bins at low $\Dnn$ is mostly absorbed by the normalizations of the backgrounds. The template fit emulates this.
In particular, in each SR (one for each lepton charge), the $\Dnn$ distribution is divided into 12 bins (of width 0.1 between $\Dnn=0.15$ and 0.85, and narrower above). Each process $P$ ($tj$; $tW$ and $s$-channel $t\bar b$; $t\bar t$; $W+b\bar b$; $W+c$; $VV$ and $Z$+jets; multijet) is represented by its predicted $\Dnn$ histogram in the SR, $T_{P,i}$ ($i$ labels the bin), which is its ``template''. ATLAS fits the data with
\begin{equation}
n_i^{\rm pred}=\sum_P \nu_P\,T_{P,i}~,\label{eq:tfmodel}
\end{equation}
where $\nu_P$ are the normalization factors of the processes and $\sigma(tj)=\nu_{tj}\,\sigma_{\rm SM}(tj)$. 

The ATLAS fit in Ref.~\cite{ATLAS2024} is a profile likelihood with 197 nuisance parameters, which fits both SRs together with control regions; the post-fit templates for each process and lepton charge are published in HEPData~\cite{HEPData2024}.
We replace the ATLAS fit with a $\chi^2$ fit of Eq.~\eqref{eq:tfmodel} to the published post-fit templates, performed separately in each SR:
\begin{equation}
\chi^2_{\rm fit}(\nu)=\sum_i\frac{\big(n_i-\sum_P\nu_P\,T_{P,i}\big)^2}{V_i}+\sum_{P\neq tj}\frac{(\nu_P-1)^2}{s_P^2}~,\label{eq:tfchi}
\end{equation}
where $n_i$ is the number of events in bin $i$ and $V_i$ is its total predicted yield, so that only the statistical uncertainties enter the bins. The $tj$ normalization $\nu_{tj}$ is free, while the backgrounds are constrained by the relative uncertainties $s_P$ of their post-fit yields in Table~6 of Ref.~\cite{ATLAS2024}: 5\% for $t\bar t$, 8\% for $tW$, 11\% for $W+b\bar b$, 22\% for $W+c$, and 20\% for $Z$+jets and diboson and for multijet.

Since the prediction of Eq.~\eqref{eq:tfmodel} is linear in the $\nu_P$, Eq.~\eqref{eq:tfchi} is a linear least-squares problem, and the fitted $\nu_{tj}$ is linear in the data:
\begin{equation}
\delta\nu_{tj}=\sum_i R_i\,\delta n_i~,\label{eq:tfresp}
\end{equation}
where $R_i=\partial\nu_{tj}/\partial n_i$ is the response which depends only on the templates, the $V_i$ and the $s_P$, and not on the observed data. The response is large in the four bins with $\Dnn>0.85$, where $tj$ makes up 55--90\% of the events, and small, or even slightly negative, at lower $\Dnn$, where an excess is absorbed by the backgrounds. As a check, injecting the SM $tj$ template itself, $\delta n_i=T_{tj,i}$, gives $\delta\nu_{tj}=1$, as it should.

To obtain the shift that the NP would induce in the measured cross-section, we add the $\Dnn$ histogram of the NP events, $s_i$, to the data, i.e., we set $\delta n_i=s_i$ in Eq.~\eqref{eq:tfresp}. The histogram $s_i$ contains all the simulated NP events, top and antitop, that pass the SR of the given lepton charge, normalized to 140 fb$^{-1}$, so that it is proportional to $\mu$; their $\Dnn$ is computed with the surrogate network (see Section~\ref{sec:new} and Appendix~\ref{app:surrogate}). The shift is then
\begin{equation}
\Delta\sigma^t_{\rm NP}=\delta\nu_{tj}\,\sigma_{\rm SM}(tj)=\sigma_{\rm SM}(tj)\sum_i R_i\,s_i~,\label{eq:tfshift}
\end{equation}
which is linear in $\mu$ and replaces Eq.~\eqref{eq:shift} of the acceptance-ratio method.\footnote{Strictly, the ATLAS post-fit template corresponds to the measured cross-section, so that $\sigma_{\rm SM}$ should be replaced here by $\sigma_{\rm meas}$. This would increase the shift by 2\% for $tj$ and 5\% for $\bar tj$, and the bounds on $\Lambda_V$ by about 1\% or less, which we neglect.} The same is done for $\bar tj$ in the $\ell^-$ SR. The two methods thus differ in how a NP event in the SR is counted: in the acceptance-ratio method each event counts as one SM $tj$ event, whereas in the template fit it counts according to the response $R_i$ of its $\Dnn$ bin, which is normalized to the ATLAS post-fit $tj$ template (the resulting shifts are compared in Section~\ref{sec:res2024}).

\subsection{The statistical treatment}\label{sec:stats}
For both the acceptance ratio and template fit methods, the bounds are derived from the shift $\Delta\sigma_{\rm NP}$ with
(for either of the $tj$ and $\bar t j$ final states)
\begin{equation}
\chi^2(\mu)=\big[\sigma_{\rm meas}-\left( \sigma_{\rm SM} + \Delta\sigma_{\rm NP} \right) \big]^T V^{-1}\big[\sigma_{\rm meas}-\left( \sigma_{\rm SM} + \Delta\sigma_{\rm NP} \right) \big],\label{eq:chi}
\end{equation}
where $\sigma_{\rm meas}$ and $\sigma_{\rm SM}$ are the measured cross-sections and their SM predictions, and $V$ is the sum of the published measurement covariance and a theory covariance, with the scale and PDF uncertainties taken as correlated across the bins. For the ratio of cross-sections $R_t= \sigma(t j)/\sigma(\bar t j)$ and for the differential cross-sections, 
the corresponding quantities are used in Eq.~\eqref{eq:chi}, e.g., for the $\chi^2(\mu)$   
analysis of $R_t$, the quantities that enter Eq.~\eqref{eq:chi} are $R_t^{\rm meas}$, $R_t^{\rm SM}$ and $\Delta R_{\rm NP}$ of Eq.~\eqref{eq:aR}.

The minimum of $\chi^2(\mu)$ gives $\hat\mu$, and $\sigma_\mu$ is defined by $\chi^2(\hat\mu+1.645\,\sigma_\mu)=\chi^2_{\rm min}+1.645^2$, 
so that the one-sided 95\% limit is:
\begin{equation}
\Lambda_{95}=\mu_{95}^{-1/4}~{\rm TeV}\quad(C=1) ~, \label{eq2:method}
\end{equation}
derived from
\begin{equation}
\mu_{95} = \hat\mu + 1.645\, \sigma_\mu ~, \label{eq:method}
\end{equation}
and referred to below as the ``Nominal'' bound. 
Note that, since the signal is proportional to $\Lambda^{-4}$, any factor $f$ in the signal yield or the uncertainty changes $\Lambda_{95}$ only by a factor of $f^{\pm1/4}$. 

For a single measurement, such as the 2024 measurement of 
the cross-sections $\sigma(tj)$ and $\sigma(\bar tj)$, 
the $\chi^2$ has one term and is minimized analytically: 
$\hat\mu=(\sigma_{\rm meas}-\sigma_{\rm SM})/a$ and $\sigma_\mu=\delta/a$, where $a=\Delta\sigma_{\rm NP}/\mu$ is the shift per unit $\mu$ and $\delta$ is the sum in quadrature of the measurement and theory uncertainties. Eq.~\eqref{eq:method} then reads $\Delta\sigma_{\rm NP}<\sigma_{\rm meas}-\sigma_{\rm SM}+1.645\,\delta$. The same holds for $R_t$, with $a$ replaced by $a_R$ of Eq.~\eqref{eq:aR}; using instead the exact $R_t(\mu)$ of Eq.~\eqref{eq:Rtmu} changes the bound by about 0.1\%. For the 2026 differential cross-sections, the full multi-bin $\chi^2$ of Eq.~\eqref{eq:chi}, with the complete covariance between the (correlated) bins, is evaluated numerically as a function of $\mu$, because there the shift is not linear in $\mu$, for two reasons: (i) in our emulation of the measurement, the NP events are added to the SM detector-level yields and the sum is unfolded with the iterative (D'Agostini) method, whose result depends non-linearly on the input spectrum; (ii) for $R_t(p_T)$ we use, in each bin, the exact ratio of the two shifted spectra, as in Eq.~\eqref{eq:Rtmu}.

Finally, as a cross-check, we also give below  the bounds on $\Lambda_V$ and $\Lambda_S$ extracted with the CL$_s$ technique \cite{CLs} (the standard ATLAS method), which treats $\hat\mu$ as a Gaussian estimator of $\mu \ge 0$ 
and the expected limit, $\mu_{95}=1.645\,\sigma_\mu$, is obtained when the data equal the SM prediction (i.e., $\hat\mu = 0$).

\section{Results: bounds on the vector ($\Ouu$) and scalar ($\mathcal{O}_{quqd}^{(1)\,3111}$) operators \label{sec:res}} 

We ``inject'' the vector operator
$\Ouu=(\bar t_R\gamma_\mu u_R)(\bar u_R\gamma^\mu u_R)$ and the scalar operator $\mathcal{O}_{quqd}^{(1)\,3111} = (\bar t_L u_R)(\bar d_L d_R)$ of Eq.~\eqref{eq:lag} into the data and derive bounds on their scales: $\Lambda_V$ (for $V_{RR}^{uu}=1$) and $\Lambda_S$ (for $S_{LR}=1$), based on 
the ATLAS 2024 and 2026 measurements of single top production $pp \to tj,\bar t j$ at the LHC, following the prescription described above 
for the reinterpretation of these measurements. 

\subsection{The 2024 ATLAS measurement \label{sec:res2024}} 

Adding $\mathcal{O}_{uu}^{3111}$ ($\mathcal{O}_{quqd}^{(1)\,3111}$) to the SM Lagrangian with 
$V_{RR}^{uu}/\Lambda_V^2=1$ TeV$^{-2}$ ($S_{LR}/\Lambda_S^2=1$ TeV$^{-2}$), we obtain 
the single top scaled cross-sections (see Eq.\eqref{eq:shift}): $K_{\rm opt}^t\simeq151$ (6.5) pb for $pp \to t j$
and $K_{\rm opt}^{\bar t}\simeq15.7$ (1.5) pb for $pp \to \bar t j$ at LO, 
so that about 90\% (82\%) of the signal is top quarks (the reason for the much smaller single top cross-sections in the scalar case is discussed in Section~\ref{sec:summary}). 
The acceptance ratio which counts the events in the SR, gives 
$r_{\rm acc}^t\simeq0.73$ (0.96) for $tj$ 
and $r_{\rm acc}^{\bar t}\simeq1.01$ (1.04) for $\bar tj$, 
so that the shifts to  $\sigma(tj)$ and
$\sigma(\bar tj)$ are
$\Delta\sigma_{\rm NP}^t\simeq110$ (6.3) pb and
$\Delta\sigma_{\rm NP}^{\bar t}\simeq16.6$ (1.6) pb per unit $\mu$.
The linear emulation of the ATLAS fit, using the published templates and the surrogate $\Dnn$ of the signal, gives $\Delta\sigma_{\rm NP}^t\simeq96$ (8.6) and $\Delta\sigma_{\rm NP}^{\bar t}\simeq15.4$ (1.2) pb.\footnote{The shifts in $\sigma(\bar tj)$, for both methods, also include the top-quark events of the signal that enter the $\ell^-$ SR with a wrong-sign muon (4.6\% of the signal there, and 2.5\% for the scalar), which is why the shift exceeds $r_{\rm acc}^{\bar t}K_{\rm opt}^{\bar t}$. This fraction is probably overestimated, since the muon isolation is applied only as a weight, but its effect is negligible; it changes the bounds on $\Lambda_V$ by about 1\% or less.}  

We see that the two results (acceptance ratio and template fit) are reasonably close. 
The template fit gives a smaller shift for the $tj$ signal in the vector case, mainly because it compares our simulated signal with the ATLAS post-fit $tj$ template, whose yield is larger than our simulated SM yield in the SR, so that the differences between our simulation and that of ATLAS do not cancel, as they do in $r_{\rm acc}$. The different $\Dnn$ distribution of the signal changes the shift by only a few per cent. For the scalar operator, the template fit gives instead a larger shift for $tj$ (8.6 against 6.3 pb), because its signal is concentrated at high $\Dnn$, where the fit is most sensitive: 25\% of its events in the SR have $\Dnn>0.93$, against 17\% for the SM $t$-channel process and 16\% for the vector operator.

\begin{table}[H]
\centering\small
\caption{95\% CL bounds, from the 2024 ATLAS measurements, on the scales $\Lambda_V$ [TeV] (for $V_{RR}^{uu}=1$) and $\Lambda_S$ [TeV] (for $S_{LR}=1$) of the vector and scalar operators $\mathcal{O}_{uu}^{3111}$ and $\mathcal{O}_{quqd}^{(1)\,3111}$, respectively. The $R_t$ limits include all experimental uncertainties, the PDF uncertainty of the prediction and the operator's contribution to $\sigma(\bar tj)$. See also text.}\label{tab:old}
\begin{tabular}{lcccccc}
\toprule
 & \multicolumn{3}{c}{Acceptance ratio} & \multicolumn{3}{c}{Template fit} \\ \cmidrule(lr){2-4}\cmidrule(lr){5-7}
Observable & Nominal & CL$_s$ & Expected & Nominal & CL$_s$ & Expected \\
\midrule
\multicolumn{7}{l}{\textit{Vector operator: $\Lambda_V$}} \\
$\sigma(tj)$ & 1.61 & 1.57 & 1.69 & 1.55 & 1.51 & 1.63 \\
$\sigma(\bar tj)$ & 1.04 & 1.02 & 1.13 & 1.02 & 1.00 & 1.11 \\
$\sigma(tj)+\sigma(\bar tj)$ & 1.45 & 1.42 & 1.55 & 1.40 & 1.37 & 1.50 \\
$R_t$ & 2.61 & 2.10 & 2.01 & 2.51 & 2.01 & 1.93 \\
\midrule
\multicolumn{7}{l}{\textit{Scalar operator: $\Lambda_S$}} \\
$\sigma(tj)$ & 0.79 & 0.77 & 0.82 & 0.85 & 0.83 & 0.89 \\
$\sigma(\bar tj)$ & 0.58 & 0.57 & 0.63 & 0.53 & 0.53 & 0.58 \\
$\sigma(tj)+\sigma(\bar tj)$ & 0.72 & 0.71 & 0.77 & 0.76 & 0.75 & 0.82 \\
$R_t$ & 1.20 & 0.96 & 0.92 & 1.40 & 1.12 & 1.07 \\
\bottomrule
\end{tabular}
\end{table}

Table~\ref{tab:old} lists our results. Evidently, the two ways  of determining the shift in the single top cross-sections (acceptance ratio and template fit) yield similar bounds. 
Also, for the inclusive cross-section measurements, i.e., $\sigma(tj)$, $\sigma(\bar tj)$ 
and $\sigma(tj) + \sigma(\bar tj)$, both statistical methods (nominal and ${\rm CL}_s$) agree and give bounds close to the expected values; the strongest bound is from 
the measurement  of the inclusive $tj$ cross-section, 
which gives $\Lambda_V \gsim 1.6$ TeV and $\Lambda_S \gsim 0.8$ TeV. 

As for the bound from the measurement of $R_t$, we see that the nominal 
and the ${\rm CL}_s$ bounds differ substantially. This is because the measured $R_t$ was about 
$1 \sigma$ below the SM prediction \cite{ATLAS2024} and the two methods treat a downward fluctuation very differently. Both operators can only raise $R_t$, so this 
downward fluctuation is in the unphysical region for them. In the 
nominal setup this fluctuation is subtracted directly from the limit and the bound get stronger than 
the measurement's real sensitivity, e.g., with a $-1.645 \sigma$ deficit the bound would become infinite. 
Thus, the nominal bounds $\Lambda_V > 2.61$ TeV and $\Lambda_S > 1.20$ TeV from $R_t$  mostly reflects the 
measured downward fluctuation and not an extra sensitivity, whereas the ${\rm CL}_s$ bound 
 and the expected value (both give $\Lambda_V \gsim 2$ TeV and $\Lambda_S \gsim 0.9$ TeV) are more reliable and robust 
 in this case.

The bounds from $R_t$ also depend on the PDF set used for the SM prediction, since $R_t^{\rm SM}$ is sensitive to the $u/d$ ratio of the proton. Table~\ref{tab:pdf} in Appendix~\ref{app:rt} gives the bounds for the different PDF sets considered by ATLAS \cite{ATLAS2024}. For the vector operator, for example, the nominal bound ranges over 2.0--3.8 TeV, whereas the CL$_s$ bound ranges only over 1.88--2.17 TeV, close to the expected range of 1.85--2.03 TeV (for the scalar operator the corresponding ranges are 0.92--1.76, 0.87--1.00 and 0.85--0.93 TeV, respectively).\footnote{The ranges for the scalar operator are narrower in TeV only because its bounds are lower; in relative terms the PDF dependence is the same for the two operators. The PDF set changes only the SM prediction $R_t^{\rm SM}$ and its uncertainty, which are common to both operators, while the operator enters only through the shift of $R_t$ per unit $\mu$, which rescales the bound on $\mu$ by the same factor for every PDF set. Since $\Lambda=\mu_{95}^{-1/4}$, the ratio $\Lambda_S/\Lambda_V$ is then the same for all the PDF sets, about 0.46.} The difference has the same origin as above: all the PDF sets predict $R_t$ above the measured value, by an amount that differs between the sets, and the nominal bound becomes stronger as this deficit grows. The CL$_s$ bound, like the expected one, reflects the actual sensitivity of the measurement, which depends little on the PDF set. For 
the ABMP16 set the measurement lies $4.1\sigma$ below the prediction, so that the nominal $\mu_{95}$ is negative, that is, even the SM ($\mu=0$) would be excluded, and the nominal method gives no bound. The data disfavor this prediction, so no meaningful bound can be derived with it; the CL$_s$ value of 2.53 TeV (1.16 TeV for the scalar) for this set should not be used either. 

A final note on the $R_t$ bound:
the ratio $R_t$ is measured more precisely than the cross-sections, as many uncertainties cancel, and the operator produces mostly top quarks, so its effect on $R_t$ is expected to be more 
pronounced. $R_t$ is, therefore, expected to be considerably more sensitive to this type of NP 
(with respect to the inclusive cross-sections), but the expected gain is nevertheless modest, as can be seen from Table~\ref{tab:old}. The reasons for that are:
\begin{enumerate}
\item From Eq.~\eqref{eq2:method}, an uncertainty smaller by a factor $f$ raises $\Lambda_V$ only by $f^{1/4}$. The relative uncertainty is 6.2\% for $\sigma(tj)$ and 2.3\% for $R_t$, including theory. This gain of 2.7 in precision is worth only a factor 1.28 in $\Lambda_V$.
\item  The relative shift per unit $\mu$ for the vector operator is 0.82 for $\sigma(tj)$ and 0.21 for $\sigma(\bar tj)$, so it is $0.82-0.21=0.61$ for $R_t$ 
(see Eq.~\eqref{eq:aR}). This is a factor of 0.75 smaller than the shift in $\sigma(tj)$. For the scalar operator, which produces relatively more anti top quarks, the relative shifts are 0.047 and 0.020, so that this factor is even smaller - 0.58.
\end{enumerate}
Together, these  two factors predict an expected gain of $(2.7\times0.75)^{1/4}=1.19$, which we indeed find: $(2.01~ {\rm TeV})/(1.69~ {\rm TeV}) \sim 1.19$,
where 2.01 TeV and 1.69 TeV are the expected bounds from $R_t$ and $\sigma(tj)$, respectively 
(see Table~\ref{tab:old}). For the scalar operator, the predicted gain is $(2.7\times0.58)^{1/4}=1.12$, again as found: $(0.92~{\rm TeV})/(0.82~{\rm TeV})\simeq1.12$ (see Table~\ref{tab:old}).

\subsection{The 2026 ATLAS measurement}\label{sec:new}

The 2026 ATLAS analysis~\cite{ATLAS2026} uses the same data set and almost the same event selection as the 2024 one, with the additional requirement $\Dnn>0.93$ (see Section~\ref{sec:atlas}). It measures the absolute and normalized $t$-channel cross-sections, unfolded to parton level, as functions of the transverse momentum and of the absolute rapidity of the top quark and of the top antiquark, together with the ratio of the top-quark to top-antiquark cross-sections. The measured distributions agree with the SM predictions at NLO and NNLO. ATLAS also interpreted them in terms of a single four-quark operator, $\Qq=(\bar Q\gamma_\mu\tau^IQ)(\bar q_i\gamma^\mu\tau^Iq_i)$, where $Q$ is the third-generation quark doublet and $i=1,2$, taking into account the change in the selection efficiency induced by this operator. In the Warsaw basis, its coefficient is $C_{Qq}^{3,1}=C_{qq}^{(3)\,ii33}+\frac16\big(C_{qq}^{(1)\,i33i}-C_{qq}^{(3)\,i33i}\big)$, with the same value for $i=1$ and $i=2$~\cite{tZ3}. Below, we use $\Qq$ to validate our emulation of the measurement, by comparing our results for this operator with those of ATLAS (see also Appendix~\ref{app:qq}).

Of these measurements, we use only the absolute distributions in $p_T(t)$ and $p_T(\bar t)$ and their ratio $R_t(p_T)$. The signals of the vector and scalar operators grow with energy and are, therefore, concentrated at high $p_T$. The rapidity distributions, which integrate over $p_T$, are much less sensitive to them, and so are the normalized distributions, in which the overall increase of the rate cancels. The $p_T(t)$ and $p_T(\bar t)$ distributions are measured in eight bins up to 500 GeV. We use them with the published covariance and migration matrices~\cite{HEPData2026}, and take the NNLO predictions as the SM; $R_t(p_T)$ is taken as the ratio of the two distributions (the published ratio is discussed in Appendix~\ref{app:tablet}). We also use the number of events observed with reconstructed 
$p_T>500$ GeV (i.e., in the detector-level ``shadow bin'' of 500--2000 GeV used in the unfolding~\cite{ATLAS2026}), which is not part of the measurement (see discussion below).

Let us now briefly describe our emulation of the ATLAS 2026 measurement: 
for this measurement, the signal from either operator would appear as additional detector-level events, which ATLAS would then unfold to parton level as if they were SM $t$-channel events. To obtain the resulting shift of the measured cross-sections, we emulate this chain in four steps:
\begin{enumerate}
\item \textbf{Selection:} The simulated signal events (top and antitop) are passed through the SR selection of Section~\ref{sec:atlas} and the requirement $\Dnn>0.93$, with $\Dnn$ computed by our surrogate of the ATLAS network (see below).
\item \textbf{Efficiency:} Each selected signal event is reweighted, according to its parton-level $p_T(t)$, so that the signal efficiency in each truth $p_T(t)$ bin is $r \times \varepsilon_{\rm ATLAS}$, where $\varepsilon_{\rm ATLAS}$ is the SM efficiency published by ATLAS and 
$r=\varepsilon_{\rm NP}/\varepsilon_{\rm SM}$ is the ratio of the signal and SM efficiencies in our simulation, i.e., the analogue of $r_{\rm acc}$ of Eq.~\eqref{eq:racc} per $p_T(t)$ bin.
\item \textbf{Detector-level yields:} The selected signal events fill the bins of the reconstructed $p_T(t)$: the eight measured bins and the ``shadow'' bin of 500--2000 GeV.
\item \textbf{Unfolding:} The signal yields are added to the SM detector-level yields, and the sum is unfolded with the published migration matrix and the same four D'Agostini iterations \cite{DAgostini} as in \cite{ATLAS2026}. The difference from the unfolded SM gives the shifts $\Delta\sigma_{\rm NP}^{t,\bar t}$ in each measured bin, which enter the $\chi^2$ of Eq.~\eqref{eq:chi}.
\end{enumerate}
The shifts $\Delta\sigma_{\rm NP}^{t,\bar t}$ are, therefore, not simply the parton-level signal: the unfolding assumes the SM efficiency and migrations, whereas the signal has its own, and the signal reconstructed above 500 GeV (which is about 38\% of the selected signal for the vector operator and 30\% for the scalar) falls in the shadow bin, which is not measured.

As mentioned earlier, the ATLAS network is not public, so we built a surrogate of it, which is described in Appendix~\ref{app:surrogate}. We use the surrogate only for the ratio $r$, for which we find (see Table~\ref{tab:scan}) $r=0.51$--0.64 at 45--175 GeV and $r=0.71$--0.77 at 215--500 GeV ($r=0.81$--1.07 and 1.16--1.22 in these $p_T$ ranges for the scalar case, whose left-handed top quark is treated by the discriminant more like that of the SM process), while the absolute efficiency is taken from ATLAS. Except in the last bin, this ratio is stable under large changes in the training of the network: from 45 to 275 GeV it stays within 30\% (12\% for the scalar) of its nominal value, while at 275--500 GeV it ranges from 0.49 to 1.10 around the nominal 0.77 (0.94--1.35 around 1.22 for the scalar), see Table~\ref{tab:scan} (the first bin, 0--45 GeV, also varies more but it contains less than 1\% of the signal and therefore has a negligible impact on out results).

Finally, as mentioned above, we validated this chain on the operator $\Qq$, for which ATLAS published the efficiencies as a function of $C_{Qq}^{3,1}$ \cite{ATLAS2026} 
(note that unlike $\mathcal{O}_{uu}^{3111}$, the operator $\Qq$ interferes with the SM at tree level). With the $s$-channel contribution of $\Qq$ ($u\bar d\to t\bar b$) included in our simulation, as in the ATLAS samples, our chain reproduces the strong decrease of the efficiency with $C_{Qq}^{3,1}$. It also shows that this decrease is due mainly to the $s$-channel and to the cancellation between the SM and interference terms, rather than to $\Dnn$; ATLAS also states that the decrease is not primarily caused by $\Dnn$.
Neither effect is present for the vector and scalar operators studied here, which produce the top quark together with a light jet and do not interfere with the SM.
A detailed discussion of this validation is given in Appendix~\ref{app:qq}.

\begin{figure}[H]
\centering\includegraphics[width=0.88\textwidth]{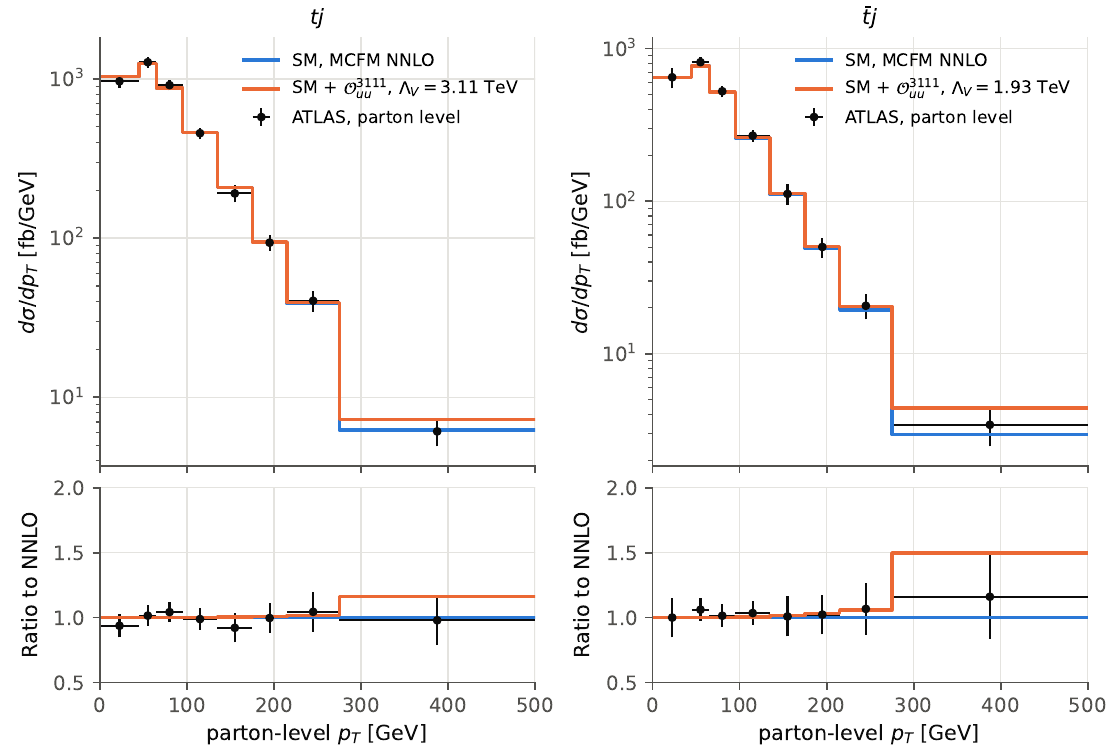}
\caption{Measured differential cross-sections, the NNLO prediction, and the prediction including the vector operator $\mathcal{O}_{uu}^{3111}$ at the limit (i.e., setting $\Lambda_V$ to its 95\% CL nominal bound) for the two single top channels. The lower panels show the measured cross-sections and the prediction including the operator, each divided by the NNLO prediction in the same bin. The scalar operator, at its limits $\Lambda_S=1.65$ TeV ($tj$) and 1.01 TeV ($\bar tj$), gives a similar picture.}\label{fig:spectrum}
\end{figure}

Our results are given in Table~\ref{tab:new} and Figure~\ref{fig:spectrum}. 
We see that the strongest bound (disregarding for now the bound from the event count 
above 500 GeV, see discussion below) arises for the top quark alone, where the  observable $d\sigma/dp_T(t)$ gives $\Lambda_V > 3.11$ TeV  and $\Lambda_S > 1.65$ TeV at 95\% CL. We see that the expected bound from $d\sigma/dp_T(t)$ is a factor of 1.7 (2.0) above that from the 2024 inclusive 
$\sigma(tj)$ measurement for the vector (scalar) case, i.e., 2.93 (1.62) against 1.69 (0.82), see Table~\ref{tab:old}; the gain comes from the last bin, 275--500 GeV.
We note that the vector operator at the limit, i.e., setting $\Lambda_V=3.11$ TeV, shifts the $tj$ cross-section in this last bin by 16\% and that in the previous bin by 2\% (17\% and 2\% for the scalar case at $\Lambda_S=1.65$ TeV), whereas the inclusive shift (i.e., for the total cross-sections) is diluted by the dominant low-$p_T$ region. The last bin alone gives 2.65 TeV (without it, 1.79 TeV) for the vector operator, or 1.42 TeV (1.04 TeV) for the scalar one, and the further gain comes from its correlation with the lower bins 
which lie in the range 0.32--0.69 (these are the correlation coefficients, i.e., the normalised off-diagonal entries of the covariance matrix, which combines the published ATLAS covariance \cite{HEPData2026} with the theory uncertainties), so that this part of the result relies on the published covariance and on the assumed correlation of the theory uncertainties. 

We also see that using $d \sigma/dp_T$ from both charges together gives $\Lambda_V>3.06$ TeV  
with an expected 2.90 TeV  and $\Lambda_S>1.63$ TeV with an expected 1.61 TeV, so that adding the antitop channel does not improve the bound. 
With different treatments of the efficiency and the response, the bound for both charges lies in the range 2.80--3.79 TeV for the vector operator and 1.51--2.03 TeV for the scalar one; see Appendix~\ref{app:unfold}. Not applying $\Dnn$ to the signal would give, in the vector case, 3.56--3.87 TeV against 3.45--3.46 TeV with $\Dnn$ and the same treatment of the response (see Table~\ref{tab:variants}); that is, a change of 3--12\%, so that the result is only slightly sensitive to it. For the scalar operator, whose signal passes the $\Dnn$ requirement almost like the SM signal, the corresponding values are 1.75--1.87 TeV against 1.85--1.86 TeV, i.e., a change of $-5\%$ to $+1\%$.

\begin{table}[H]
\centering\small
\caption{95\% CL bounds on the scales $\Lambda_V$ [TeV] (for $V_{RR}^{uu}=1$) of the vector operator $\mathcal{O}_{uu}^{3111}$ and $\Lambda_S$ [TeV] (for $S_{LR}=1$) of the scalar operator $\mathcal{O}_{quqd}^{(1)\,3111}$ from the 2026 ATLAS measurement. The nominal method 
doesn't apply to the event count above 500 GeV. See also text.}\label{tab:new}
\begin{tabular}{lccc}
\toprule
Observable & Nominal & CL$_s$ & Expected \\
\midrule
\multicolumn{4}{l}{\textit{Vector operator: $\Lambda_V$}} \\
$d\sigma/dp_T(t)$ & 3.11 & 2.89 & 2.93 \\
$d\sigma/dp_T(\bar t)$ & 1.93 & 1.89 & 2.07 \\
$d\sigma/dp_T$, both charges & 3.06 & 2.85 & 2.90 \\
$R_t(p_T)$ & 1.97 & 1.88 & 1.96 \\
$R_t(p_T)$, published ratio (Appendix~\ref{app:tablet}) & 1.74 & 1.68 & 1.79 \\
$d\sigma/dp_T(t)$, 275--500 GeV only & 2.65 & 2.52 & 2.61 \\
Event count above 500 GeV, $\ell^+$ & -- & 4.70 & 4.48 \\
\midrule
\multicolumn{4}{l}{\textit{Scalar operator: $\Lambda_S$}} \\
$d\sigma/dp_T(t)$ & 1.65 & 1.57 & 1.62 \\
$d\sigma/dp_T(\bar t)$ & 1.01 & 0.97 & 1.02 \\
$d\sigma/dp_T$, both charges & 1.63 & 1.55 & 1.61 \\
$R_t(p_T)$ & 1.15 & 1.10 & 1.15 \\
$R_t(p_T)$, published ratio (Appendix~\ref{app:tablet}) & 1.00 & 0.96 & 1.02 \\
$d\sigma/dp_T(t)$, 275--500 GeV only & 1.42 & 1.36 & 1.41 \\
Event count above 500 GeV, $\ell^+$ & -- & 2.55 & 2.43 \\
\bottomrule
\end{tabular}
\end{table}

For the ratio $R_t(p_T)$, the situation is less favorable than for the inclusive $R_t$ (see discussion above). The sensitivity comes almost entirely from the last bin, 275--500 GeV, where the signal is concentrated. In the lower bins, many uncertainties are common to $tj$ and $\bar tj$ and largely cancel in the ratio, whose relative uncertainty (4--15\%) is well below the sum in quadrature of those of the two cross-sections. In the last bin, however, the dominant uncertainties, those of the modelling of the $t$-channel process (NLO matching) and the statistical ones, are separate for $tj$ and $\bar tj$ and do not cancel: the relative uncertainty is 20\% for $d\sigma/dp_T(t)$ and 28\% for $d\sigma/dp_T(\bar t)$, whereas that of the ratio is $\pm0.68$ on a value of 1.8--2.3 (see Appendix~\ref{app:tablet}); that is 30--38\%, close to the sum in quadrature of the two (34\%). Thus $R_t(p_T)$ gives $\Lambda_V>1.97$ TeV against $\Lambda_V > 3.06$ TeV for the cross-sections of both charges combined, or $\Lambda_V > 1.74$ TeV with the published ratio (1.15, 1.63 and 1.00 TeV for the scalar operator).

{\bf Events above 500 GeV:}
ATLAS reports 7 ($\ell^+$) and 8 ($\ell^-$) events with reconstructed $p_T>500$ GeV \cite{ATLAS2026}, which were not used in its measurement, while about 38\% (30\%) of the selected signal for the vector (scalar) cases lies there. The expected SM count is obtained from the published migration matrix, whose shadow bin row gives 8.6 SM $t$-channel events reconstructed above 500 GeV. For the backgrounds, which are not published for this shadow bin, we assume that the background-to-signal ratio of the highest measured bin 275--500 GeV (9\%) applies also to  $p_T > 500$ GeV. This gives a total of $9.4\pm2.8$ events for $\ell^+$, with an assumed 30\% uncertainty. Then, the 95\% CL Poisson CL$_s$ limit on the signal is 7.6 events,\footnote{The nominal method does not apply to the event count above 500 GeV, since only 7 events are observed there, for which a Gaussian treatment is not appropriate.} whereas the vector operator gives 3729 events for $V_{RR}^{uu}/\Lambda_V^2=1$ TeV$^{-2}$, so that $\Lambda_V>4.70$ TeV (expected 4.48 TeV).\footnote{Recall that the signal yield scales as $\mu=(C/\Lambda_V^2)^2$, so that for $C=1$ it is $N_{\rm sig}(\Lambda_V)=3729\,(1~{\rm TeV}/\Lambda_V)^4$. Requiring $N_{\rm sig}<7.6$ gives $\mu_{95}=7.6/3729$ and so from Eq.~\eqref{eq2:method} 
we obtain $\Lambda_{95}=\mu_{95}^{-1/4}=(3729/7.6)^{1/4}\simeq4.70$ TeV.}  The scalar operator gives 323 events in the shadow bin for $S_{LR}/\Lambda_S^2=1$ TeV$^{-2}$, corresponding to $\Lambda_S>2.55$ TeV (expected 2.43 TeV). This is the strongest bound from the existing data, but also the least controlled: ATLAS publishes no efficiency in this region, and the surrogate overestimates the SM yield there, so we scale the signal by the ratio of the ATLAS and surrogate SM yields in this region $\sim 0.45$. Without this scale the bound on the scale of the vector operator would be 5.73 TeV and, without any $\Dnn$ effect, it is 8.92 TeV (3.11 and 4.13 TeV for the scalar operator). In the $\ell^-$ channel, where both operators contribute little, $8$ events are observed for $3.3$ expected, a mild excess (a probability of 0.034 for at least $8$ events, with the same 30\% uncertainty) that cannot be due to either operator, since this would give a much larger excess for $\ell^+$ SR.

\section{A dedicated analysis: optimizing with respect to the NP}\label{sec:opt}
The ATLAS selection was designed for the SM process. Here, we would like to 
estimate what a selection which is designed for the NP dynamics, i.e., $\mathcal{O}_{uu}^{3111}$ and $\mathcal{O}_{quqd}^{(1)\,3111}$, would reach with the same data set. As our benchmark observable for this study we use a single count, the sum of the selected events of the $tj$ and $\bar tj$ channels ($\ell^+$ and $\ell^-$); other choices such as separate charges, bins in $p_T(t)$ or the ratio, are discussed at the end of this section and are summarized in Table~\ref{tab:optvar}. We optimize the expected limit on a grid of cuts on eight variables, using all the slices of the backgrounds,\footnote{Above $p_T(t)=620$ GeV, the SM $t$-channel background is taken from our LO 4FS sample, which has no negative weights, scaled to the MC@NLO yield of the preselection in the same region by 1.07 ($tj$) and 1.17 ($\bar tj$).} with assumed normalization uncertainties of 15\% (SM $t$-channel), 20\% ($t\bar t$), 25\% ($tW$) and 40\% ($W$+jets),\footnote{These values are estimates. They are larger than the post-fit uncertainties in the inclusive SR (Table~6 of Ref.~\cite{ATLAS2024}), since the optimized selection relies on the simulated tails of the backgrounds, and they are ordered by how well each process is known in this region: the SM $t$-channel process is measured differentially up to 500 GeV, in agreement with the NNLO prediction \cite{ATLAS2026}; the $t\bar t$ cross-section is well known, but its modelling at high $p_T$ is less precise; for $tW$, the separation from $t\bar t$ adds an uncertainty that grows in the tails; and $W$+jets, with its heavy-flavour content, is the least well known. The exact values are not critical: halving or doubling all of them will change the bound by at most $2\%$ ($4\%$) for the vector (scalar) operator), because the uncertainty of the ${\cal O}(10)$ background events is dominated by their statistical fluctuation.} and without $\Dnn$. The optimal selection is given in Table~\ref{tab:optcuts}. 
For the scalar operator $\mathcal{O}_{quqd}^{(1)\,3111}$ we use a slightly different selection, re-optimised for it (second column of Table~\ref{tab:optcuts}), because of the validity of the EFT description. 
In particular, the scalar signal is much smaller (by a factor of about 23 for unit coefficients, see Section~\ref{sec:summary}), and its expected bound, $\Lambda_S>3.4$ TeV for $S_{LR}=1$, is close to the invariant masses $m(tj)$ of the selected events. With the selection optimised for $\mathcal{O}_{uu}^{3111}$, which requires $m(tj)>2.5$ TeV, 30\% of the selected scalar signal has $m(tj)>\Lambda_S$, and when only the signal events with $m(tj)<\Lambda_S$ are kept, no value of $\Lambda_S$ above 1 TeV can be excluded. The re-optimised selection gives the same expected bound (3.42 against 3.40 TeV, with 19.1 instead of 11.1 background events), but only 21\% of its selected signal has $m(tj)>\Lambda_S$, and keeping only the events with $m(tj)<\Lambda_S$ still gives $\Lambda_S>3.1$ TeV. 
The selections of Table~\ref{tab:optcuts} have $11.1\pm0.9\,({\rm MC~statistics})\pm1.3\,({\rm normalization})$ background events for $\mathcal{O}_{uu}^{3111}$ and $19.1\pm1.2\,({\rm MC~statistics})\pm2.3\,({\rm normalization})$ for $\mathcal{O}_{quqd}^{(1)\,3111}$ (see Table~\ref{tab:optyields}). 
\begin{table}[H]
\centering\small
\caption{The dedicated selection: the preselection and the optimised requirements, where ``none'' means no requirement beyond the preselection. Here $j$ is the leading jet other than the leading $b$-tagged jet, and $t$ is the top quark reconstructed from the lepton, the neutrino and the leading $b$-tagged jet. The objects are defined as in Section~\ref{sec:atlas}. The two columns give the selections optimised for $\mathcal{O}_{uu}^{3111}$ and for the scalar operator $\mathcal{O}_{quqd}^{(1)\,3111}$ (see also text).}\label{tab:optcuts}
\begin{tabular}{lll}
\toprule
Variable & \multicolumn{2}{l}{Requirement} \\
 & $\mathcal{O}_{uu}^{3111}$ & $\mathcal{O}_{quqd}^{(1)\,3111}$ \\
\midrule
\multicolumn{3}{l}{\textit{Preselection (both operators)}} \\
Charged lepton & \multicolumn{2}{l}{exactly one, $p_T>28$ GeV} \\
Jets & \multicolumn{2}{l}{at least two, $p_T>30$ GeV, $|\eta|<4.5$} \\
$b$-tagging & \multicolumn{2}{l}{at least one, $|\eta|<2.5$, 60\% working point} \\
$E_T^{\rm miss}$ & \multicolumn{2}{l}{$>30$ GeV} \\
$H_T$(jets) & \multicolumn{2}{l}{$>350$ GeV} \\
\midrule
\multicolumn{3}{l}{\textit{Optimised requirements}} \\
Number of jets & $\le3$ & $\le3$ \\
Number of $b$-tagged jets & none & exactly one \\
$m_T(W)$ & none & none \\
$m(\ell b)$ & $<160$ GeV & $<160$ GeV \\
$m(tj)$ & $>2500$ GeV & $>2250$ GeV \\
$p_T(j)$ & $>800$ GeV & none \\
$|\eta(j)|$ & none & none \\
$p_T(t)$ & $>600$ GeV & $>800$ GeV \\
\bottomrule
\end{tabular}
\end{table}
The expected limit at each grid point is the CL$_s$ limit of a Poisson count, because the Gaussian formula of Eq.~\eqref{eq:method} is not valid with few events, and would drive the selection to a very small background. 
At the optimum, the expected CL$_s$ upper limit on the signal at 95\% CL is 8.8 events, so the expected bound is $\Lambda_V>7.8$ TeV in the vector case (the selected signal for $V_{RR}^{uu}/\Lambda_V^2=1$ TeV$^{-2}$ is $\sim31\,700$ ($tj+\bar tj$) events, so that $\Lambda_{95} \sim (31\,700/8.8)^{1/4}$ TeV) and 
$\Lambda_S>3.4$ TeV in the scalar case.

Since the cuts are chosen and the limit evaluated on the same simulated events, the bound may be optimistic (a selection bias). To estimate this, we split the simulated events randomly into two halves, choose the cuts on one half, and evaluate them on the other independent half. The median over 12 splits is $\Lambda_V>7.4$ TeV on the independent half against $\Lambda_V>7.7$ TeV on the half used for choosing and $\Lambda_S>3.38$ TeV against $\Lambda_S>3.42$ TeV for the scalar operator (we quote the median because of a single simulated event with a large weight, see Appendix~\ref{app:stress} \shr{not understood !}). Thus the bound above may be optimistic by about 5\% for the vector operator and 1\% for the scalar one.
Also, removing the MC statistical uncertainty of the background ($\pm0.9$ and $\pm1.2$ events for the vector and scalar operators, respectively) raises the expected bound by only 0.4\% for both operators, so that the size of the simulated samples does not limit the result.

\begin{table}[H]
\centering\small
\caption{Yields for 140.1 fb$^{-1}$ of data in the optimised selections for $\mathcal{O}_{uu}^{3111}$ and, in parentheses, for the scalar operator $\mathcal{O}_{quqd}^{(1)\,3111}$. The optimised selection depends on the operator (see Table~\ref{tab:optcuts}), so that the background yields differ as well. The signal is shown at the expected limit, $\Lambda_V=7.8$ TeV for $V_{RR}^{uu}=1$ ($\Lambda_S=3.4$ TeV for $S_{LR}=1$), where the sum of its $\ell^+$ and $\ell^-$ yields equals the limit of 8.8 (11.2) events.}\label{tab:optyields}
\begin{tabular}{lrrrr}
\toprule
Process & $\ell^+$ & $\ell^-$ & MC error & MC events \\
\midrule
Signal at the expected limit & 8.34 (9.93) & 0.44 (1.31) & 0.30 (0.35) & 2\,324 (2\,906) \\
SM $t$-channel & 3.94 (6.06) & 1.24 (1.98) & 0.46 (0.26) & 900 (1\,394) \\
$t\bar t$ & 2.39 (4.29) & 2.19 (3.56) & 0.47 (0.61) & 183 (357) \\
$tW$ & 0.09 (0.26) & 0.06 (0.17) & 0.06 (0.10) & 12 (33) \\
$W$+jets & 0.91 (2.51) & 0.23 (0.32) & 0.56 (0.93) & 46 (77) \\
\midrule
Total background & \multicolumn{2}{c}{11.06 (19.14)} & 0.87 (1.15) & \\
\bottomrule
\end{tabular}
\end{table}

Table~\ref{tab:optvar} addresses more choices of observable. We see that
\begin{itemize}
\item The single count of all events passing the optimal selections of Table~\ref{tab:optcuts} (our baseline, with a Poisson CL$_s$ limit) gives the expected bounds $\Lambda_V>7.8$ TeV and $\Lambda_S>3.4$ TeV for the vector and scalar operators, respectively, each with its own selection.
\item A differential analysis does not do much better than the single count: dropping the requirement 
$p_T(t)>600$ GeV ($p_T(t)>800$ GeV for the scalar operator) and using instead the $p_T(t)$ distribution in bins above 300 GeV (300, 400, \ldots, 1500 GeV), with all other optimal cuts kept and the bins combined with a likelihood ratio, improves the limit by only 1\% (2\% for the scalar case), as most of the sensitivity is in one region with little background.
\item Separating the lepton charges adds 3\% (2\% for the scalar), both for the single count (``Two bins'' in Table~\ref{tab:optvar}) and for the $p_T(t)$ bins, because the signal is almost entirely $\ell^+$ (95\% for the vector and 88\% for the scalar), and the $\ell^-$ events then serve only to reduce the background.
\item Using the ratio alone, at its own optimum, gives $\Lambda_V > 7.7$ TeV, 
comparable to the single count; for the scalar it gives $\Lambda_S > 3.1$ TeV, 8\% below the single count. 
\item As for the ATLAS selection, a threshold on $p_T(t)$ gives $\Lambda_V > 2.5, 4.2, 5.5$ TeV ($\Lambda_S > 1.2, 2.0, 2.5$ TeV for the scalar) for $p_T(t) > 275, 500, 700$ GeV, respectively, which shows that most of the gain comes from reaching higher energies.
\end{itemize}

\begin{table}[H]
\centering\small
\caption{Expected 95\% CL bounds on $\Lambda_V$ (for $V_{RR}^{uu}=1$) and $\Lambda_S$ (for $S_{LR}=1$) for variations of the dedicated analysis. Each operator uses its own optimised selection (Table~\ref{tab:optcuts}).}\label{tab:optvar}
\begin{tabular}{lcc}
\toprule
Dedicated analysis & Expected $\Lambda_V$ [TeV] & Expected $\Lambda_S$ [TeV] \\
\midrule
Single count, both charges, Poisson (CL$_s$), baseline & 7.8 & 3.4 \\
$p_T(t)$ bins above 300 GeV, both charges & 7.9 & 3.5 \\
$p_T(t)$ bins above 300 GeV, split charge & 8.1 & 3.6 \\
Two bins, $\ell^+$ and $\ell^-$ & 8.0 & 3.5 \\
Ratio $N(\ell^+)/N(\ell^-)$, re-optimised, Gaussian & 7.7 & 3.1 \\
ATLAS selection, $p_T(t)>275$ GeV, no $D_{\rm nn}$, Gaussian & 2.5 & 1.2 \\
ATLAS selection, $p_T(t)>500$ GeV, no $D_{\rm nn}$, Gaussian & 4.2 & 2.0 \\
ATLAS selection, $p_T(t)>700$ GeV, no $D_{\rm nn}$, Gaussian & 5.5 & 2.5 \\
\bottomrule
\end{tabular}
\end{table}

These numbers are projections based on a parametrised detector simulation, which does not include the degradation of the detector performance at very high $p_T$ (a lower $b$-tagging efficiency and higher mistag rates) or the multijet background. Imposing each of these effects by hand, as well as larger backgrounds or a signal reduced by half, lowers the expected bound to 6.2--7.2 TeV for the vector operator (2.6--3.2 TeV for the scalar operator), i.e., by 6--20\% (6--25\%), the largest effect being that of the multijet background (see Appendix~\ref{app:stress}).

\section{Summary}\label{sec:summary}
The aim of this work was to examine how precision measurements of single-top production at the LHC, $pp \to tj$, 
which were designed and optimized for the SM $t$-channel process $u b \to td$, 
can be used to constrain new physics that modifies this process. As an example, we chose a vector and a scalar  
flavor-changing $tqqq$ contact interaction of the top quark with three light quarks of the first generation, 
$(\bar{t}_{R} \gamma_{\mu} u_{R}) (\bar{u}_{R} \gamma^{\mu} u_{R})$ and $(\bar{t}_{L}  u_{R}) (\bar{d}_{L} d_{R})$,  
which contribute to $pp \to tj$ via $uu\to tu$ and  $ud\to td$, respectively. 
In the SMEFT basis, these four-quark interactions correspond to the operators 
$\mathcal{O}_{uu}$ and $\mathcal{O}_{quqd}^{(1)}$ with flavor indices $3111$, which are poorly constrained. 
The contribution to $pp \to tj$ of these operators do not interfere with the SM, so that it 
scales as $\Lambda^{-4}$ and should, therefore, 
appear mainly as an excess of top quarks at high energies. 
The analysis presented in this work applies to other effective interactions or models that produce 
a single top quark together with a light jet; this is addressed below and in Appendix \ref{app:allopts}.

We have reinterpreted the recent ATLAS measurements \cite{ATLAS2024,ATLAS2026} of the inclusive and differential 
$tj$ and $\bar t j$ cross-sections and their ratio, studying the propagation of the NP signal through the experimental analysis: 
the event selection, the multivariate discriminant trained on the SM process, 
the fit and/or the unfolding as well as the statistical treatment. 
In particular, since the acceptance of the NP signal differs from that of the SM, 
a simple rescaling of the measured cross-sections is not possible. 
We, therefore, emulated the ATLAS analyses with the information published by the experiment 
and validated the emulation on a different four-quark operator for which ATLAS published its results. 
We then compared the sensitivity of the different observables, the inclusive and differential cross-sections and their ratio, and estimated how much a 
dedicated selection, designed specifically for the NP signal, could gain.

\begin{figure}[H]
\centering\includegraphics[width=0.84\textwidth]{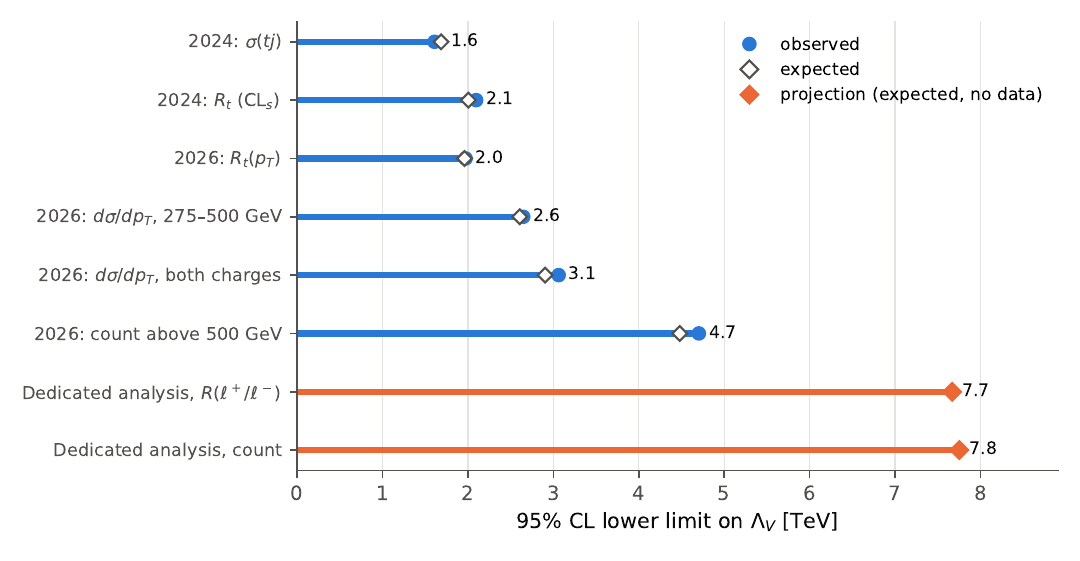}
\caption{Summary of the 95\% CL bounds on $\Lambda_V$ for $V_{RR}^{uu}=1$ in Eq.~\eqref{eq:lag}. The dedicated-analysis values are projections.}\label{fig:summary}
\end{figure}

\begin{figure}[H]
\centering\includegraphics[width=0.84\textwidth]{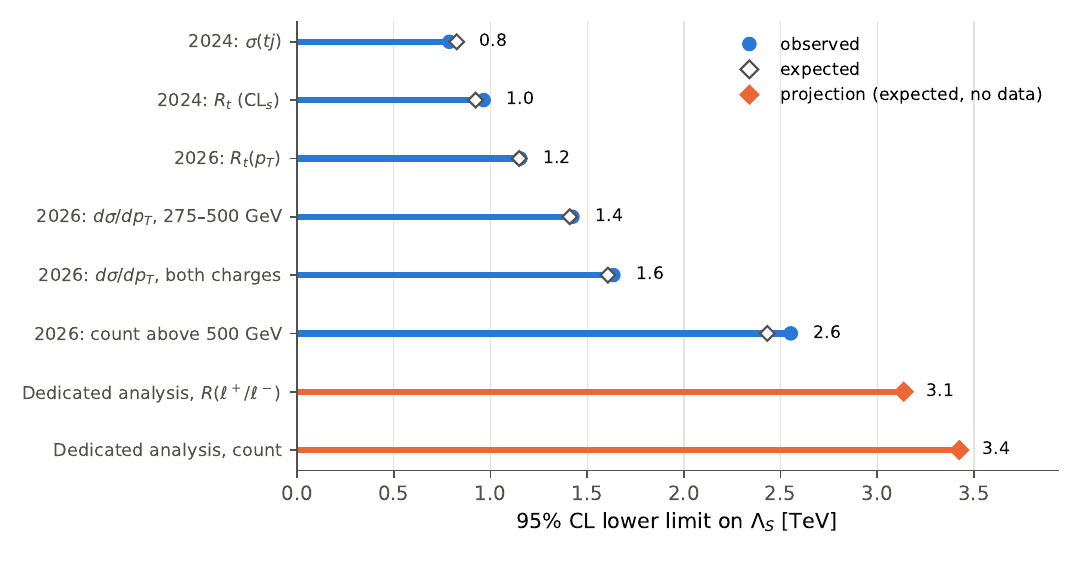}
\caption{Summary of the 95\% CL bounds on $\Lambda_S$ for $S_{LR}=1$ in Eq.~\eqref{eq:lag}. 
The dedicated analysis are projections and uses here the selection re-optimized for the scalar operator (see Table~\ref{tab:optcuts}).}\label{fig:summaryS}
\end{figure}

Figures~\ref{fig:summary} and~\ref{fig:summaryS} summarize our main results for the vector and the scalar operators, $\mathcal{O}_{uu}^{3111}$ and $\mathcal{O}_{quqd}^{(1)3111}$, respectively, i.e., 
the 95\% CL bounds on the scale of the NP, setting $V_{RR}^{uu}=1$ and $S_{LR}=1$ and 
all numbers rounded to one decimal place.
In particular, we find that:
(1) the reinterpretation of the 2024 ATLAS inclusive measurement gives 
the bound $\Lambda_V \gsim 2.1$ TeV on the vector contact term ($\Lambda_S \gsim 1.0$ TeV on the scalar one), using the ratio of cross-sections, $R_t = \sigma(tj)/\sigma(\bar t j)$; this is
about 30\% (20\%) better than the inclusive cross-section observable, (2) the differential 2026 ATLAS measurement improves the bounds on $\Lambda_V$ and $\Lambda_S$ by a factor of $ \sim 2$ relative to the inclusive cross-section and by
$\sim 50\%$ ($\sim 70\%$ for the scalar) relative to $R_t$, because of the high-$p_T$ bins,
(3) the count above 500 GeV in the $tj$ channel, gives stronger bounds of $\Lambda_V \gsim 4.7$ TeV and $\Lambda_S \gsim 2.6$ TeV, but as explained in the text, 
it is the least reliable bound,
(4) a dedicated selection, optimized for the NP signal (reaching higher energies) would have a substantially better sensitivity to this type of NP; the expected 
reach being $\Lambda_V \gsim 8$ TeV and $\Lambda_S \gsim 3.4$ TeV, and (5) the bounds on the scalar operator are weaker than those on the vector one by about a factor of 2 for all observables. The main reason is its smaller cross-section, i.e., for unit coefficients, 
$\sigma(pp\to tj)=6.5$ pb for the scalar operator $\mathcal{O}_{quqd}^{(1)3111}$ against $\sigma(p.p.\to tj) =151$ pb for the vector case $\mathcal{O}_{uu}^{3111}$.\footnote{Since the signal scales as $\Lambda^{-4}$, a factor of $151/6.5 \sim 23$ in the cross-section corresponds to a factor of $23^{1/4}\approx2.2$ in the bound. This is partly compensated by a larger acceptance of the scalar signal after the $\Dnn$ requirement, since its top quark is left-handed, as in the SM $t$-channel process, so that the SM-trained discriminant treats it more like the SM signal.}

We have also checked the robustness of these results in several ways. 
In particular, for the bounds from the ATLAS measurements, we find that:
\begin{itemize}[label=$\checkmark$]
\item alternative treatments of the signal efficiency and of the response (see Table~\ref{tab:variants}) change the bound from $d\sigma/dp_T$ for both charges combined by $-9\%$ to $+24\%$ for the vector operator and by $-8\%$ to $+24\%$ for the scalar one. Only one of them, a bin-by-bin correction instead of the unfolding with the migration matrix, lowers it, so that our nominal treatment is conservative.
\item our emulation of the ATLAS unfolding recovers a test spectrum, the SM one enhanced by up to 50\% at high $p_T$, to within 1\% (see Appendix~\ref{app:unfold}).
\item the ratio $r$ of the signal and SM efficiencies, on which these bounds rely, is stable under different trainings of the surrogate network, except in the last $p_T(t)$ bin (see Appendix~\ref{app:surrogate}).
\item the surrogate reproduces the decrease of the efficiency found by ATLAS for operator $\Qq$ that they studied, although it may overestimate the efficiency of a pure NP signal at the highest $p_T$, which would lower the bounds by up to about 20\% (see Appendix~\ref{app:qq}).
\item the CL$_s$ bound from $R_t$ varies by about 10\% between PDF sets (see Appendix~\ref{app:rt}).
\end{itemize}
For the dedicated analysis:
\begin{itemize}[label=$\checkmark$]
\item halving or doubling the background normalization uncertainties changes the projected bound by at most 2\% for the vector case  and 4\% for the scalar case, and removing the MC statistical uncertainty changes it by less than 0.5\%.
\item the selection bias, estimated by choosing the cuts on one half of the simulated events and evaluating them on the other half, is about 5\% and 1\% for the vector and scalar operators, respectively (see Section~\ref{sec:opt}).
\item pessimistic assumptions on the detector response at high $p_T$ and a multijet background lower the bound by 6--20\% (6--25\%) for the vector (scalar) operator (Appendix~\ref{app:stress}).
\end{itemize}

As for the validity of the effective description of the bounds presented in Figures~\ref{fig:summary} and~\ref{fig:summaryS}: 
in the effective theory, for an s-channel heavy mediator the bound is meaningful if the energies involved are below the scale of NP, i.e., in our case $m(tj),m(\bar t j) < \Lambda$. Note that no such constraint exists for $t$- or $u$-channel heavy mediators, for which the relevant momentum transfer is smaller than 
$m(tj)$, so that, in this case, $m(tj)<\Lambda$ is a conservative choice and not a requirement. For $d\sigma/dp_T(t)$, keeping only the signal events with $m(tj)<\Lambda_V$ in the vector case and, solving for the bound self-consistently, gives $\Lambda_V > 3.08$ TeV against $\Lambda_V > 3.11$ TeV with all events included (see Table~\ref{tab:new}). That is, for the vector case,  dropping the events above $\Lambda_V$ lowers the bound by only $\sim 1\%$, and so the EFT description is self-consistent in this case. 
Furthermore, in the dedicated analysis for the vector operator, a fraction of 0.2\% of the selected signal has $m(tj)$ above the bound, so the limit is self-consistent also in this case. 
For the scalar operator, whose bounds are lower and therefore closer to the energies probed, the EFT description for an s-channel heavy mediator is less robust: for $d\sigma/dp_T(t)$, the self-consistent bound is 1.41 TeV, against 1.65 TeV with all events (i.e., lower by about 15\%). In the dedicated analysis for the scalar operator we find that 21\% of the selected signal has $m(tj)$ above the bound, with a self-consistent expected limit of 
$\Lambda_S > 3.1$ TeV, which is about 9\% lower than the bound $\Lambda_S > 3.4$ TeV reported in Figure \ref{fig:summaryS}. We note that with the selection that was optimized for the vector operator, no self-consistent limit on $\Lambda_S$ would exist, which is why we applied a different selection, optimized for the scalar operator  (see Section~\ref{sec:opt}). 
It should also be clear that for a smaller coupling in the underlying UV physics, i.e., $C < 1$, the limit on the heavy mediator mass falls, since the effective scale probed is $\Lambda_{\rm eff} = \Lambda/\sqrt{C}$.

We have also repeated our analysis for all the SMEFT operators of Eqs.~\eqref{eq:O1}--\eqref{eq:O11} that contribute to $pp\to tj,\bar tj$, i.e., for all their flavor assignments with one index equal to 3 on a field that contains the top quark and the other three indices equal to 1. 
The observed and expected bounds from all the ATLAS measurements are listed in Appendix \ref{app:allopts}, while Figure~\ref{fig:allops} below shows the expected bounds from the dedicated analysis on the scale of each operators, 
for a unit coefficient, i.e., $\mathcal L_{\rm NP}=(1/\Lambda^2)(\mathcal O+{\rm h.c.})$, 
using the selection which was optimized for $\mathcal{O}_{uu}^{3111}$ (see Table~\ref{tab:optcuts}). That is, with no further optimization adjusted for each of the operators;  
a selection re-optimized for each operator would improve the expected bounds 
of the dedicated analysis only slightly (see Appendix \ref{app:allopts}).  
We see that, with the dedicated analysis, the expected bounds for the color-singlet vector 
operators, the 
color-octet vector operators, the color-singlet scalar operators and the color-octet scalar operators are in the range 
$\Lambda \gsim 5 - 10 ~{\rm TeV}$,  
$\Lambda \gsim 3.5 - 4.5 ~{\rm TeV}$, $\Lambda \gsim 3.4 - 3.8 ~{\rm TeV}$  and $\Lambda \gsim 2.3 - 2.7 ~{\rm TeV}$, 
respectively; the strongest bounds are 
on $\mathcal{O}_{qq}^{(1)3111}$ and $\mathcal{O}_{qq}^{(3)3111}$.\footnote{Note that the bounds listed in Figure~\ref{fig:allops} are close to what a simple scaling with the cross-section would give.  
In particular, since the selection and the background are the same for all operators, the bound depends only on the 
selected signal yield, $\varepsilon\,\sigma/\Lambda^4$, where $\sigma$ is the total ($tj+\bar tj$) cross-section for a unit coefficient and $\varepsilon$ the selection efficiency. For example, the bound on 
$\mathcal{O}_{qq}^{(3)\,3111}$ can be estimated from the expected bound on  $\mathcal{O}_{uu}^{3111}$ (which is 7.8 TeV) by 
$\Lambda \simeq 7.8\,{\rm TeV}\times\left[ \sigma(\mathcal{O}_{qq}^{(3)\,3111})/\sigma(\mathcal{O}_{uu}^{3111})\right]^{1/4} \sim 9.7$ TeV, against the value $\Lambda > 10.1$ TeV reported in Figure~\ref{fig:allops} (see also discussion in Appendix \ref{app:allopts}).}

\begin{figure}[H]
\centering\includegraphics[width=\textwidth]{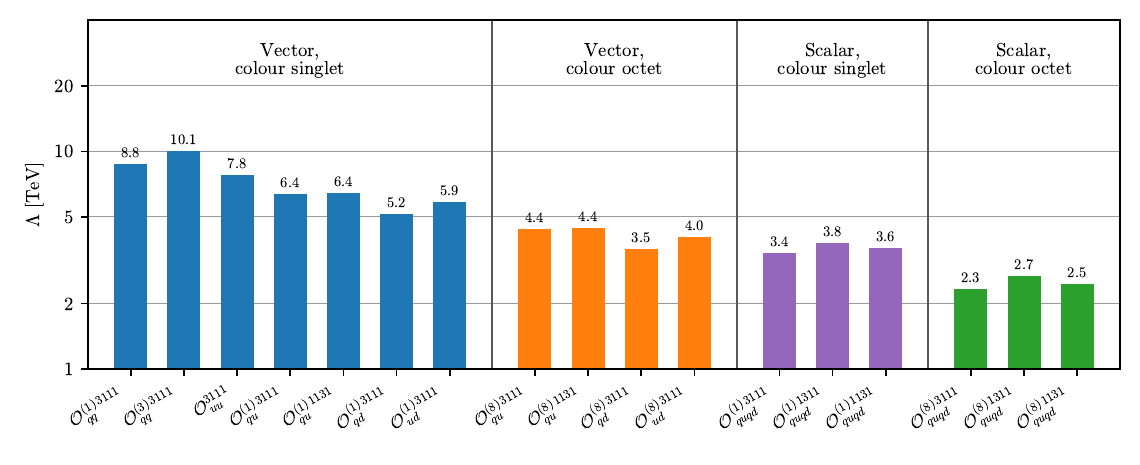}
\caption{Expected 95\% CL bounds from the dedicated analysis, on the scale $\Lambda$ of all the SMEFT operators that contribute to $pp\to tj,\bar tj$ (see Table \ref{tab:match}), for a unit coefficient and all with a common selection that was optimized for vector operator  $\mathcal{O}_{uu}^{3111}$.}\label{fig:allops}
\end{figure}

Finally, we encourage the experimental groups 
at the LHC to follow up on our dedicated selection and 
we emphasize that, for the study of this type of NP, it would be valuable for the experiments to publish the event count and acceptance at higher $p_T$ and to apply a selection without the SM-trained discriminant.

\section*{AI disclosure}
This work was carried out with the help of Claude Code (Anthropic, model Claude Opus 5.5), an AI coding assistant that runs commands on the authors' computer. The AI assistant was used to execute the authors' instructions and complete assigned calculation tasks; it did not make any scientific choices. In particular, it:
\begin{itemize}
\item Ran the simulation chain: MadGraph5\_aMC@NLO with SMEFTsim, MadSpin, Pythia~8 and Delphes. 
\item Retrieved the published ATLAS results from HEPData. 
\item Wrote the analysis code, which include the event selection, the surrogate of the ATLAS neural network, the emulation of the unfolding, the statistical analysis and the optimization of the dedicated selection. 
\end{itemize}
The physics question, the choice of NP operators and the underlying heavy physics that generates them, 
the statistical method and the conventions were set by the authors. 
The authors wrote the manuscript, directed the analysis, checked its intermediate results by 
performing specific validation tests. 
Also the simulation and the surrogate network were validated against published ATLAS results, see  Appendices~\ref{app:samples}--\ref{app:qq}.

The authors take full responsibility for the content of this paper.

\newpage

\appendix
\section{Event samples and comparison with ATLAS}\label{app:samples}
Table~\ref{tab:samples} lists the simulated event samples for the SM signal and background and for the NP signals generated by the vector and scalar operators $\mathcal{O}_{uu}^{3111}$  
and $\mathcal{O}_{quqd}^{(1)\,3111}$, respectively. The cross-sections fall steeply with energy, so a single sample would contain very few events at high energy. We therefore generated each process in several pieces (``slices''), each covering a different range of one variable: $p_T(t)$, $m_{t\bar t}$ or $H_T$. Each SM slice is generated with a lower cut on this variable, but we use it only in a range that starts somewhat above the cut (last column of Table~\ref{tab:samples}), since events close to the cut are not described reliably. For the NLO samples (MC@NLO) this margin is 25--50 GeV.
The signal slices, the same for the two operators, are generated instead with $p_T(t)<300$ GeV, $140<p_T(t)<920$ GeV and without a cut and are used for $p_T(t)<150$, $150<p_T(t)<900$ and $p_T(t)>900$ GeV, respectively.
\begin{table}[H]
\centering\footnotesize
\caption{Simulated event samples for the signal and background processes. Cross-sections are at the generator level, before branching ratios, and are given for the range used (last column), so that the entries of each process add up to its total cross-section; for the NP signal they are for $\mu=1$, i.e., $V_{RR}^{uu}=1$, $\Lambda_V=1$ TeV or $S_{LR}=1$, $\Lambda_S=1$ TeV, in Eq.~\eqref{eq:lag}.}\label{tab:samples}
\begin{tabular}{llrrl}
\toprule
Sample & Generation & Events & $\sigma$ [pb] & Range used \\
\midrule
$\mathcal{O}_{uu}^{3111}$ top & LO & 100\,000 & 9.66 & $p_T(t)<150$ \\
$\mathcal{O}_{uu}^{3111}$ top & LO & 600\,000 & 81.3 & $150<p_T(t)<900$ \\
$\mathcal{O}_{uu}^{3111}$ top & LO & 100\,000 & 60 & $p_T(t)>900$ \\
$\mathcal{O}_{uu}^{3111}$ antitop & LO & 100\,000 & 2.93 & $p_T(t)<150$ \\
$\mathcal{O}_{uu}^{3111}$ antitop & LO & 200\,000 & 10.7 & $150<p_T(t)<900$ \\
$\mathcal{O}_{uu}^{3111}$ antitop & LO & 100\,000 & 2.02 & $p_T(t)>900$ \\
$\mathcal{O}_{quqd}^{(1)\,3111}$ top & LO & 100\,000 & 0.78 & $p_T(t)<150$ \\
$\mathcal{O}_{quqd}^{(1)\,3111}$ top & LO & 600\,000 & 4.14 & $150<p_T(t)<900$ \\
$\mathcal{O}_{quqd}^{(1)\,3111}$ top & LO & 100\,000 & 1.61 & $p_T(t)>900$ \\
$\mathcal{O}_{quqd}^{(1)\,3111}$ antitop & LO & 100\,000 & 0.315 & $p_T(t)<150$ \\
$\mathcal{O}_{quqd}^{(1)\,3111}$ antitop & LO & 200\,000 & 1.01 & $150<p_T(t)<900$ \\
$\mathcal{O}_{quqd}^{(1)\,3111}$ antitop & LO & 100\,000 & 0.139 & $p_T(t)>900$ \\
SM $tj$ & MC@NLO 5FS & 100\,000 & 121 & $p_T(t)<125$ \\
SM $tj$ & MC@NLO 5FS & 200\,000 & 9.59 & $125<p_T(t)<160$ \\
SM $tj$ & MC@NLO 5FS & 200\,000 & 8.32 & $160<p_T(t)<250$ \\
SM $tj$ & MC@NLO 5FS & 200\,000 & 2.36 & $250<p_T(t)<450$ \\
SM $tj$ & MC@NLO 5FS & 100\,000 & 0.233 & $p_T(t)>450$ \\
SM $\bar tj$ & MC@NLO 5FS & 100\,000 & 74.7 & $p_T(t)<125$ \\
SM $\bar tj$ & MC@NLO 5FS & 200\,000 & 5.29 & $125<p_T(t)<160$ \\
SM $\bar tj$ & MC@NLO 5FS & 200\,000 & 4.18 & $160<p_T(t)<250$ \\
SM $\bar tj$ & MC@NLO 5FS & 200\,000 & 1.09 & $250<p_T(t)<450$ \\
SM $\bar tj$ & MC@NLO 5FS & 100\,000 & 0.0879 & $p_T(t)>450$ \\
SM $tj$ & LO 4FS & 300\,000 & 88.9 & $p_T(t)<135$ \\
SM $tj$ & LO 4FS & 200\,000 & 12.9 & $p_T(t)>135$ \\
SM $\bar tj$ & LO 4FS & 100\,000 & 54 & $p_T(t)<135$ \\
SM $\bar tj$ & LO 4FS & 150\,000 & 6.56 & $p_T(t)>135$ \\
$t\bar t$ & LO & 100\,000 & 432 & $m_{t\bar t}<800$ \\
$t\bar t$ & LO & 200\,000 & 24.3 & $800<m_{t\bar t}<1100$ \\
$t\bar t$ & LO & 100\,000 & 5.71 & $1100<m_{t\bar t}<1500$ \\
$t\bar t$ & LO & 300\,000 & 1.22 & $1500<m_{t\bar t}<2200$ \\
$t\bar t$ & LO & 400\,000 & 0.123 & $m_{t\bar t}>2200$ \\
$tW$ & LO & 100\,000 & 56.7 & $p_T(t)<300$ \\
$tW$ & LO & 100\,000 & 0.797 & $300<p_T(t)<600$ \\
$tW$ & LO & 100\,000 & 0.0211 & $p_T(t)>600$ \\
$W$+jets & LO & 300\,000 & 123 & $250<H_T<600$ \\
$W$+jets & LO & 200\,000 & 6.71 & $600<H_T<1000$ \\
$W$+jets & LO & 200\,000 & 0.953 & $1000<H_T<1800$ \\
$W$+jets & LO & 200\,000 & 0.0585 & $H_T>1800$ \\
\bottomrule
\end{tabular}
\end{table}
Table~\ref{tab:yields} compares our predicted numbers of events in the ATLAS signal regions with those of ATLAS. For the SM $t$-channel process our yields are about 10\% lower than the ATLAS ones. For $t\bar t$ our yield is about 27\% higher. This, however, does not affect the reinterpretation of the ATLAS measurements, since we use the ATLAS background estimates. For the dedicated analysis it makes our result conservative, since a larger background gives a weaker bound. Our $W$+jets samples are needed only for the dedicated analysis, since in the reinterpretation of the ATLAS measurements we use the ATLAS background estimates. They were therefore generated only for $H_T>250$ GeV, so that they do not cover the full ATLAS signal region and their yield cannot be compared with ATLAS. 
Note that the dedicated analysis requires $H_T({\rm jets})>350$ GeV and, its optimal selection with $p_T(j)>800$ GeV, implies $H_T({\rm jets})>800$ GeV, where only 1.6\% of the $W$+jets events have a generator-level $H_T$ below 275 GeV. The selection for the scalar operator has no requirement on $p_T(j)$, but its requirements on $m(tj)$ and $p_T(t)$ select hard events as well: all the selected $W$+jets events have $H_T({\rm jets})>1.1$ TeV, and none has a generator-level $H_T$ below 300 GeV.\footnote{$H_T$ is computed at the generator level from the quarks and gluons of the hard process, before the parton shower, while $H_T$(jets) is computed from the reconstructed jets, after the shower, hadronisation and detector simulation. The two differ because the shower radiation can form additional jets, partons can fall outside the jet acceptance or below the jet $p_T$ threshold and the jet energies are smeared by the detector. In particular, $H_T$(jets) can be larger than $H_T$, so that $W$+jets events generated below the 250 GeV cut, which are missing from our sample, could pass a requirement on $H_T$(jets) close to 250 GeV.}

\begin{table}[H]
\centering\small
\caption{Yields in the ATLAS signal regions, without a requirement on $\Dnn$: our simulation (``this work''), the ATLAS post-fit values of Ref.~\cite{ATLAS2024} (``ATLAS'') and their ratio.}\label{tab:yields}
\begin{tabular}{lrrrrrr}
\toprule
 & \multicolumn{3}{c}{$\ell^+$ SR} & \multicolumn{3}{c}{$\ell^-$ SR} \\ \cmidrule(lr){2-4}\cmidrule(lr){5-7}
Process & this work & ATLAS & ratio & this work & ATLAS & ratio \\
\midrule
SM $t$-channel & 155\,754 & 169\,019 & 0.92 & 98\,472 & 108\,860 & 0.90 \\
$t\bar t$ & 336\,490 & 265\,355 & 1.27 & 335\,290 & 264\,860 & 1.27 \\
$tW$ & 45\,169 & 50\,687 & 0.89 & 45\,969 & 48\,822 & 0.94 \\
\bottomrule
\end{tabular}
\end{table}

\section{The surrogate of the ATLAS neural-network discriminant $\Dnn$}\label{app:surrogate}
The discriminant $D_{\rm nn}$ is the output of the neural network used by ATLAS to separate SM $t$-channel single-top events, with scores near 1, from background processes such as $t\bar t$ and $W$+jets, with scores near 0. It combines 17 kinematic variables (listed in Table~2 of Ref.~\cite{ATLAS2024}: $m(jb)$, $|\eta(j)|$, $m(\ell\nu b)$, $m_T(W)$, \ldots, with $j$ the untagged jet and $b$ the $b$-tagged jet) of each event into one number between 0 and 1. The 2026 measurement retains only events with $D_{\rm nn}>0.93$, whereas the 2024 measurement 
uses a fit of the full $D_{\rm nn}$ distribution.

The trained network is not public, so $D_{\rm nn}$ cannot be evaluated directly for 
the NP events. Yet it is needed for both measurements: the $\Dnn$ distribution of the NP events enters the template fit of the 2024 measurement (Section~\ref{sec:TF}), and the fraction passing $\Dnn>0.93$ determines how much signal enters the 2026 measurement. We therefore construct a surrogate, which is a replica of the network built from the published information:
\begin{itemize}
\item it has the same 17 input variables and the same structure as the ATLAS network;
\item it is trained (on our simulated events) to separate SM $t$-channel events from the background processes;
\item its output is rescaled, without changing the ordering of the events, so that the SM $t$-channel $D_{\rm nn}$ distribution equals the published ATLAS distribution;
\item it is then applied to the NP events, to obtain their $D_{\rm nn}$ distribution and the fraction passing $D_{\rm nn}>0.93$.
\end{itemize}
The same network, trained and calibrated only on SM and background events, is applied to the events of both operators; it was not retrained or tuned for either of them.

The surrogate is, therefore, an approximation of the true network, which reproduces the published background distributions (which are not used in the calibration) with the exception of $W+b\bar b$, whose fraction above 0.93 is low by about a factor of 3. Its SM efficiency in individual $p_T(t)$ bins differs from the ATLAS one by a factor of 0.47--1.63. We, therefore, 
do not use its absolute efficiency; instead we use only the ratio per $p_T(t)$ bin, $r=\varepsilon({\rm NP})/\varepsilon({\rm SM})$, multiplied by the SM efficiency published by ATLAS. 
This ratio is stable under 13 different trainings of the network (except in the last bin), 
and this stability is the main reason for relying on it, eventhough 
the absolute efficiencies change considerably. In the last bin, 275--500 GeV, it ranges from 0.49 to 1.10 around the nominal 0.77 for the vector operator case (0.94--1.35 around 1.22 for the scalar case), see Table~\ref{tab:scan}. It is about 0.51--0.64 for $45<p_T(t)<175$ GeV and about 0.71--0.77 for $215<p_T(t)<500$ GeV for the vector case (0.81--1.07 and 1.16--1.22 for the scalar case).

\paragraph{\underline{Relation to the acceptance ratio of inclusive  cross-sections:}}
For the inclusive rate measurements, the shift of the measured cross-section produced by the operator is $\Delta\sigma_{\rm NP}=r_{\rm acc}K_{\rm opt}\,\mu$, with $r_{\rm acc}=\varepsilon_{\rm NP}/\varepsilon_{\rm SM}$ (see Eqs.~\eqref{eq:shift} and~\eqref{eq:racc}), where the ratio $r_{\rm acc}$ is a single number for the total rate, integrated over all $p_T(t)$ and it enters the 2024 bounds on $\sigma(tj)$ and $R_t$.
The ratio $r$, which is used for the measurements of the differential cross-sections, has the same definition as $r_{\rm acc}$ but it is a different number. In particular, it is evaluated separately in each truth $p_T(t)$ bin up to 500 GeV, for the selection with $D_{\rm nn}>0.93$, and it enters the 2026 differential bounds. We emphasize that the ratio $r_{\rm acc}$ is not an average of $r$ over the bins: its numerator and denominator are inclusive efficiencies, each averaged over its own $p_T(t)$ spectrum, and the NP spectrum is much harder than the SM one. For example, in the $\mathcal{O}_{uu}^{3111}$ case, about 66\% of the top quarks are produced above 500 GeV (51\% for the scalar operator), where ATLAS has no measured bin, so that this region contributes to $r_{\rm acc}$ but not to $r$.

\paragraph{\underline{Validation:}} Table~\ref{tab:nn} compares the surrogate with the published distributions of $\Dnn$ \cite{HEPData2024}, and Table~\ref{tab:eff} gives the efficiencies per bin. In Table~\ref{tab:eff}, the first row is the SM efficiency of ATLAS, which includes the requirement $\Dnn>0.93$, whereas the other rows are our efficiencies. 
In particular, a comparison between rows 2 (no $\Dnn$) and 3 (surrogate) for the SM shows that the $\Dnn$ requirement lowers the efficiency by a factor of about 4--7. 
The row ``SM (LO) surrogate / ATLAS'' shows the difference between the surrogate and the ATLAS 
result with $\Dnn$ discussed above. The ratios $r$ for the two operators (rows 9 and 12) use our LO SM sample, which is of the same order as our signal samples and has no negative weights; the NLO rows are given for comparison only. With the NLO sample in the denominator of $r$, the bound from $d\sigma/dp_T(t)$ would be 3.40 TeV instead of 3.11 TeV for the vector case (1.81 TeV instead of 1.65 TeV for the scalar case), see Table~\ref{tab:variants}. Note that the 2024 acceptance ratio $r_{\rm acc}$, which involves no $\Dnn$ requirement, uses our NLO sample. 

In Table~\ref{tab:scan} we give the range of $r$ under different trainings, which vary the training samples, the training length and the regularization. The amount of regularization was chosen to match the SM efficiency at high $p_T$ and the background distributions, so that these two comparisons are not independent of the surrogate.

\begin{table}[H]
\centering\small
\caption{Fractions of events with $\Dnn>0.93$ and with $\Dnn<0.15$ (first bin) in the $\ell^+$ SR: ATLAS post-fit against the surrogate. The $tj$ fractions agree by construction (calibration).}\label{tab:nn}
\begin{tabular}{lcccc}
\toprule
 & \multicolumn{2}{c}{Fraction with $D_{\rm nn}>0.93$ [\%]} & \multicolumn{2}{c}{Fraction in the first bin ($D_{\rm nn}<0.15$) [\%]} \\ \cmidrule(lr){2-3}\cmidrule(lr){4-5}
Process & ATLAS & surrogate & ATLAS & surrogate \\
\midrule
$tj$ (calibrated) & 17.12 & 17.12 & 3.4 & 3.4 \\
$t\bar t$ & 0.44 & 0.39 & 31.2 & 35.6 \\
$tW$ & 0.43 & 0.43 & 22.3 & 25.7 \\
$W+b\bar b$ & 0.66 & 0.21 & 23.2 & 25.0 \\
$W+c$ & 1.51 & 1.61 & 20.7 & 24.5 \\
\bottomrule
\end{tabular}
\end{table}

\begin{table}[H]
\centering\footnotesize
\caption{Selection efficiency (in units of $10^{-3}$) and the ratios $r$ for the vector and scalar operators per truth $p_T(t)$ bin in the $tj$ channel. See also text.}\label{tab:eff}
\resizebox{\textwidth}{!}{%
\begin{tabular}{lcccccccc}
\toprule
$p_T$ bin [GeV] & 0--45 & 45--65 & 65--95 & 95--135 & 135--175 & 175--215 & 215--275 & 275--500 \\
\midrule
ATLAS, SM, with $D_{\rm nn}$ (Fig.~14 in \cite{ATLAS2026}) & 0.90 & 2.49 & 2.54 & 1.88 & 1.55 & 1.42 & 1.57 & 1.47 \\
this work, SM (NLO), no $D_{\rm nn}$ & 3.62 & 11.14 & 11.59 & 11.07 & 9.58 & 9.46 & 7.19 & 6.96 \\
this work, SM (NLO), surrogate & 0.52 & 2.27 & 2.17 & 2.68 & 2.58 & 1.95 & 1.50 & 1.66 \\
this work, SM (LO), surrogate & 0.43 & 1.41 & 1.88 & 2.03 & 2.01 & 2.16 & 2.12 & 2.39 \\
\quad its MC error [\%] & 6 & 5 & 4 & 5 & 3 & 5 & 6 & 7 \\
SM (LO) surrogate / ATLAS & 0.47 & 0.57 & 0.74 & 1.08 & 1.30 & 1.52 & 1.35 & 1.63 \\
$\mathcal{O}_{uu}^{3111}$, surrogate & 0.18 & 0.77 & 1.20 & 1.03 & 1.17 & 1.34 & 1.50 & 1.85 \\
\quad its MC error [\%] & 48 & 25 & 15 & 12 & 9 & 7 & 5 & 3 \\
$r=\varepsilon(\mathcal{O}_{uu}^{3111})/\varepsilon({\rm SM,\,LO})$ & 0.43 & 0.55 & 0.64 & 0.51 & 0.58 & 0.62 & 0.71 & 0.77 \\
$\mathcal{O}_{quqd}^{(1)\,3111}$, surrogate & 0.42 & 1.51 & 1.78 & 1.64 & 1.87 & 2.16 & 2.45 & 2.91 \\
\quad its MC error [\%] & 29 & 16 & 11 & 10 & 6 & 5 & 4 & 2 \\
$r=\varepsilon(\mathcal{O}_{quqd}^{(1)\,3111})/\varepsilon({\rm SM,\,LO})$ & 0.99 & 1.07 & 0.95 & 0.81 & 0.93 & 1.00 & 1.16 & 1.22 \\
\bottomrule
\end{tabular}
}
\end{table}

\begin{table}[H]
\centering\footnotesize
\caption{The ratio $r$ per truth $p_T(t)$ bin in the $tj$ channel
for the vector and the scalar operators. $r$ is shown for the nominal training of the surrogate and the smallest and the largest values among 13 trainings that differ in the training samples, the training length and the regularisation.}\label{tab:scan}
\begin{tabular}{lcccccccc}
\toprule
$p_T$ bin [GeV] & 0--45 & 45--65 & 65--95 & 95--135 & 135--175 & 175--215 & 215--275 & 275--500 \\
\midrule
\multicolumn{9}{l}{\textit{Vector operator}} \\
$r$, smallest of the 13 trainings & 0.24 & 0.44 & 0.54 & 0.39 & 0.41 & 0.48 & 0.57 & 0.49 \\
$r$, nominal training & 0.43 & 0.55 & 0.64 & 0.51 & 0.58 & 0.62 & 0.71 & 0.77 \\
$r$, largest of the 13 trainings & 0.45 & 0.66 & 0.65 & 0.54 & 0.63 & 0.66 & 0.78 & 1.10 \\
\midrule
\multicolumn{9}{l}{\textit{Scalar operator}} \\
$r$, smallest of the 13 trainings & 0.94 & 0.95 & 0.84 & 0.76 & 0.85 & 0.93 & 1.03 & 0.94 \\
$r$, nominal training & 0.99 & 1.07 & 0.95 & 0.81 & 0.93 & 1.00 & 1.16 & 1.22 \\
$r$, largest of the 13 trainings & 1.38 & 1.12 & 0.97 & 0.87 & 0.97 & 1.02 & 1.22 & 1.35 \\
\bottomrule
\end{tabular}
\end{table}

\section{Validation with the ATLAS result for the NP operator $\Qq$}\label{app:qq}
The operator $\Qq=(\bar Q\gamma_\mu\tau^IQ)(\bar q_i\gamma^\mu\tau^Iq_i)$ was studied in the ATLAS 2026 analysis \cite{ATLAS2026}: ATLAS generated $t$-channel and $s$-channel samples with $\Qq$ turned on and published the details of the calculation of the bound, e.g., the efficiency ratios $\varepsilon(C)/\varepsilon(0)$ per truth $p_T$ bin (Fig.~14 of Ref.~\cite{ATLAS2026}), where here $C\equiv C_{Qq}^{3,1}/\Lambda^2$ is the Wilson coefficient of $\Qq$, in TeV$^{-2}$ (i.e., $\Lambda=1$ TeV) and $\varepsilon(C)$ is the selection efficiency (SR and $\Dnn>0.93$) per truth $p_T(t)$ bin of single-top production ($t$- and $s$-channel) with $\Qq$ added. Since $\Qq$ interferes with the SM, the cross-section at a given $C$ is the sum of the SM ($C=0$), the interference term ($\propto C$) and the quadratic pure NP term ($\propto C^2$); $\varepsilon(0)$ is thus the SM efficiency.

Table~\ref{tab:fig} compares our calculated $\varepsilon(C)/\varepsilon(0)$ with Fig.~14a of Ref.~\cite{ATLAS2026}. The fall of the efficiency at high $p_T$ is reproduced, with 0.16 against 0.16 in the top bin at $C=0.4$. The largest difference is in the top bin at $C=1$ (0.23 against 0.05), where the SM and the interference terms nearly cancel. At $C=-0.6$, where the interference and quadratic terms add up, about 60\% of the top-bin cross-section comes from the quadratic term, and the surrogate gives a smaller fall, 0.84 against 0.58. Since at $C=-0.6$ the top bin is dominated by the quadratic (pure NP) term, as is the signal of $\mathcal{O}_{uu}^{3111}$, this suggests that the surrogate may overestimate the efficiency of a pure NP signal at the highest $p_T$, which would lower our bounds on $\Lambda_V$ by up to about 20\%. ATLAS states that the effect is not primarily caused by $\Dnn$, and we find the same: without $\Dnn$ the top-bin ratio at $C=1$ is already 0.52. It is important to note that none of the surrogate settings was adjusted to these numbers, so that this comparison is an independent test of the surrogate.

\begin{table}[H]
\centering\footnotesize
\caption{A comparison of the efficiency ratio $\varepsilon(C)/\varepsilon(0)$ per truth $p_T$ bin for $\Qq$ in the $tj$ channel. See also text.}\label{tab:fig}
\begin{tabular}{lcccccccc}
\toprule
$p_T$ bin [GeV] & 0--45 & 45--65 & 65--95 & 95--135 & 135--175 & 175--215 & 215--275 & 275--500 \\
\midrule
$C=-0.6$: ATLAS & 0.87 & 0.98 & 0.94 & 1.05 & 1.01 & 0.96 & 0.80 & 0.58 \\
\quad surrogate & 1.02 & 0.97 & 0.97 & 0.90 & 1.02 & 0.90 & 0.82 & 0.84 \\
$C=0.4$: ATLAS & 0.86 & 1.01 & 1.00 & 1.01 & 0.76 & 0.99 & 0.57 & 0.16 \\
\quad surrogate & 0.98 & 1.01 & 1.01 & 1.03 & 0.87 & 0.85 & 0.69 & 0.16 \\
$C=1.0$: ATLAS & 0.81 & 0.98 & 0.89 & 0.80 & 0.52 & 0.29 & 0.09 & 0.05 \\
\quad surrogate & 0.95 & 0.99 & 1.00 & 0.96 & 0.50 & 0.36 & 0.20 & 0.23 \\
\bottomrule
\end{tabular}
\end{table}

Finally, as a check of our statistical treatment, we applied it to the ATLAS parametrisation of the dependence of the differential $tj$ and $\bar tj$ cross-sections on $C_{Qq}^{3,1}$ (Table~22 of Ref.~\cite{ATLAS2026}), with the published covariances. A $\Delta\chi^2=3.84$ scan (95\% CL) gives $C_{Qq}^{3,1}\in[-0.075,0.161]$ TeV$^{-2}$ (expected $[-0.097,0.116]$ TeV$^{-2}$), against the ATLAS result $[-0.12,0.12]$ TeV$^{-2}$. The width of our interval (0.24) agrees with the ATLAS one (0.24), but its centre is shifted by 0.04, for which we have no explanation. The shift remains when we replace the $\Delta\chi^2$ scan by a Bayesian integration or change the treatment of the theory uncertainties.

\section{Unfolding and treatment of the response}\label{app:unfold}
We tested our emulation of the ATLAS unfolding, which uses the published migration matrices and efficiencies, in two ways. First, folding the SM parton-level spectrum to detector level and unfolding it again returns the SM spectrum exactly, as it should. Second, we multiplied the SM parton-level spectrum by a factor that rises linearly from 1 in the lowest $p_T(t)$ bin to 1.5 in the highest one (above 500 GeV), which mimics a signal concentrated at high $p_T$. After folding and unfolding, this factor is recovered, in both channels, to within 1\% in the lowest bin, 0.5\% in the other bins and 0.1\% above 175 GeV. Thus the four D'Agostini iterations, which start from the SM spectrum, do not pull a spectrum that differs from the SM back towards it. 
\begin{table}[H]
\centering\footnotesize
\caption{Observed (expected) bounds on $\Lambda_V$ [TeV] (for $V_{RR}^{uu}=1$) and $\Lambda_S$ [TeV] (for $S_{LR}=1$) for different treatments of the signal efficiency and of the response. Here $r=\varepsilon_{\rm NP}/\varepsilon_{\rm SM}$ is the ratio of the signal and SM efficiencies in our simulation (with the surrogate $\Dnn$ and, nominally, our LO SM sample) and $\varepsilon_{\rm ATLAS}$ is the SM efficiency published by ATLAS, so that $r\times\varepsilon_{\rm ATLAS}$ is the signal efficiency per truth $p_T(t)$ bin; ``surrogate efficiency alone'' uses instead our absolute signal efficiency, and ``no $D_{\rm nn}$'' the signal efficiency without the requirement $\Dnn>0.93$. The response is treated with the published ATLAS migration matrix, with a matrix built from our simulation (``own matrix''), or with a simple efficiency correction in each bin (``bin-by-bin correction'').}\label{tab:variants}
\resizebox{\textwidth}{!}{%
\begin{tabular}{lcccc}
\toprule
Treatment of the efficiency and the response & $d\sigma/dp_T(t)$ & both charges & $R_t(p_T)$ & $R_t(p_T)$, published \\
\midrule
\multicolumn{5}{l}{\textit{Vector operator: $\Lambda_V$}} \\
$r\times\varepsilon_{\rm ATLAS}$ (nominal SM sample), ATLAS matrix (nominal) & 3.11 (2.93) & 3.06 (2.90) & 1.97 (1.96) & 1.74 (1.79) \\
$r\times\varepsilon_{\rm ATLAS}$ (5FS SM sample, Fig.~14 of \cite{ATLAS2026}), ATLAS matrix & 3.39 (3.19) & 3.34 (3.17) & 2.38 (2.35) & 2.18 (2.26) \\
$r\times\varepsilon_{\rm ATLAS}$, $r$ with our NLO SM sample, ATLAS matrix & 3.40 (3.21) & 3.34 (3.17) & 2.21 (2.19) & 1.98 (2.04) \\
$r\times\varepsilon_{\rm ATLAS}$ (nominal SM sample), bin-by-bin correction & 2.85 (2.63) & 2.80 (2.66) & 1.81 (1.78) & 1.57 (1.61) \\
surrogate efficiency alone, ATLAS matrix & 3.84 (3.62) & 3.79 (3.58) & 2.47 (2.46) & 2.23 (2.30) \\
surrogate efficiency alone, own matrix & 3.51 (3.24) & 3.45 (3.21) & 2.27 (2.24) & 2.05 (2.12) \\
surrogate efficiency alone, bin-by-bin correction & 3.52 (3.24) & 3.46 (3.27) & 2.28 (2.24) & 2.01 (2.08) \\
no $D_{\rm nn}$, own matrix & 3.61 (3.40) & 3.56 (3.37) & 2.32 (2.30) & 2.09 (2.16) \\
no $D_{\rm nn}$, bin-by-bin correction & 3.94 (3.62) & 3.87 (3.64) & 2.75 (2.69) & 2.47 (2.56) \\
\midrule
\multicolumn{5}{l}{\textit{Scalar operator: $\Lambda_S$}} \\
$r\times\varepsilon_{\rm ATLAS}$ (nominal SM sample), ATLAS matrix (nominal) & 1.65 (1.62) & 1.63 (1.61) & 1.15 (1.15) & 1.00 (1.02) \\
$r\times\varepsilon_{\rm ATLAS}$ (5FS SM sample, Fig.~14 of \cite{ATLAS2026}), ATLAS matrix & 1.80 (1.76) & 1.78 (1.74) & 1.33 (1.32) & 1.19 (1.22) \\
$r\times\varepsilon_{\rm ATLAS}$, $r$ with our NLO SM sample, ATLAS matrix & 1.81 (1.76) & 1.78 (1.74) & 1.27 (1.26) & 1.12 (1.15) \\
$r\times\varepsilon_{\rm ATLAS}$ (nominal SM sample), bin-by-bin correction & 1.52 (1.50) & 1.51 (1.49) & 1.06 (1.06) & 0.92 (0.93) \\
surrogate efficiency alone, ATLAS matrix & 2.05 (1.97) & 2.03 (1.95) & 1.41 (1.39) & 1.25 (1.29) \\
surrogate efficiency alone, own matrix & 1.87 (1.81) & 1.85 (1.80) & 1.31 (1.30) & 1.17 (1.20) \\
surrogate efficiency alone, bin-by-bin correction & 1.88 (1.83) & 1.86 (1.81) & 1.30 (1.29) & 1.14 (1.17) \\
no $D_{\rm nn}$, own matrix & 1.77 (1.73) & 1.75 (1.71) & 0.92 (0.92) & 0.72 (0.73) \\
no $D_{\rm nn}$, bin-by-bin correction & 1.90 (1.84) & 1.87 (1.82) & 1.08 (1.08) & 0.87 (0.88) \\
\bottomrule
\end{tabular}
}
\end{table}

Table~\ref{tab:variants} gives the bounds for different treatments of the efficiency and the response, and Table~\ref{tab:bins} lists the inputs of the fit used in our analysis per bin, for the ATLAS 2026 differential measurement in the $tj$ channel. 
We note the following:
\begin{itemize}
\item The nominal treatment is the most conservative of those using the ATLAS matrix. 
\item ATLAS published two SM efficiencies per truth $p_T(t)$ bin: the one implied by the migration matrix, obtained from the nominal SM sample used in the unfolding, and the one of Fig.~14 of Ref.~\cite{ATLAS2026}, obtained from a different (5FS) SM sample used in the EFT study. They differ by a factor of 0.72--1.19 from bin to bin. We use the former as $\varepsilon_{\rm ATLAS}$, since it is the efficiency that enters the ATLAS unfolding; the latter gives the second row of Table~\ref{tab:variants}. 
\item ATLAS published the covariance of the $tj$ and of the $\bar tj$ measurements separately, but not the correlations between the two channels, which are needed for the combined fit of both charges and for $R_t(p_T)$. These can be obtained from the published effects of the 193 systematic uncertainties (nuisance parameters) on each bin. The uncertainties of the covariance rebuilt in this way are 0.74--1.04 times the published ones, so it is not complete; we therefore use the published covariance within each channel and the rebuilt one only for the correlations between the channels.
\item Table~\ref{tab:variants} has two columns for $R_t(p_T)$. ATLAS published the ratio $R_t(p_T)$ directly (Table~20 of Ref.~\cite{ATLAS2026}), but its values are not the ratio of the published $tj$ and $\bar tj$ cross-sections (see discussion in Appendix~\ref{app:tablet} below). Our nominal $R_t(p_T)$ is the ratio of the published cross-sections, used with the published covariance of the ratio, while the column ``$R_t(p_T)$, published'' uses the published ratio itself, as a variation. The latter gives weaker bounds, by 12\% (13\%) for the vector (scalar) operator with the nominal treatment.
\end{itemize}

\begin{table}[H]
\centering\footnotesize
\caption{Inputs of the differential fit, $tj$ channel. The shift at the limit is that of the operator at its nominal bound from $d\sigma/dp_T(t)$, i.e., $\Lambda_V=3.11$ TeV and $\Lambda_S=1.65$ TeV for the vector and scalar operators, respectively.}\label{tab:bins}
\resizebox{\textwidth}{!}{%
\begin{tabular}{lcccccccc}
\toprule
$p_T(t)$ bin [GeV] & 0--45 & 45--65 & 65--95 & 95--135 & 135--175 & 175--215 & 215--275 & 275--500 \\
\midrule
Data [fb/GeV] & 965.8 & 1273.5 & 914.2 & 455.9 & 190.9 & 93.6 & 40.4 & 6.1 \\
MCFM NNLO [fb/GeV] & 1030.5 & 1254.5 & 877.1 & 461.2 & 207.2 & 93.9 & 38.7 & 6.2 \\
Relative uncertainty, measurement & 0.09 & 0.08 & 0.07 & 0.08 & 0.12 & 0.11 & 0.15 & 0.20 \\
Relative uncertainty, theory & 0.03 & 0.04 & 0.03 & 0.03 & 0.02 & 0.03 & 0.03 & 0.05 \\
$r$, vector operator & 0.43 & 0.55 & 0.64 & 0.51 & 0.58 & 0.62 & 0.71 & 0.77 \\
Shift at the limit / NNLO, vector operator & 0.000 & 0.000 & 0.001 & 0.001 & 0.003 & 0.008 & 0.016 & 0.161 \\
$r$, scalar operator & 0.99 & 1.07 & 0.95 & 0.81 & 0.93 & 1.00 & 1.16 & 1.22 \\
Shift at the limit / NNLO, scalar operator & 0.000 & 0.000 & 0.001 & 0.002 & 0.005 & 0.011 & 0.023 & 0.169 \\
\bottomrule
\end{tabular}
}
\end{table}

\section{PDF dependence of $R_t$}\label{app:rt}
Table~\ref{tab:pdf} gives the $R_t$ bounds for the PDF sets in Fig.~8 of Ref.~\cite{ATLAS2024}. The total uncertainty of the measurement is 2.2\%, with contributions of 0.6\% (statistical), 0.9\% (signal modelling), 1.5\% (background modelling), 0.8\% (MC statistics), 0.9\% (PDF) and 1.0\% (jets) \cite{ATLAS2024}. 
We see that the nominal bound depends strongly on the PDF set, since the measured $R_t$ lies 
below most of the predictions and the nominal limit becomes stronger as the deficit grows. 
This is addressed in more detail in section \ref{sec:res2024}.

\begin{table}[H]
\centering\small
\caption{The SM prediction of $R_t$ (the range of the NNLO band in Fig.~8 of Ref.~\cite{ATLAS2024}) and the nominal, CL$_s$ and expected bounds on $\Lambda_V$ (for $V_{RR}^{uu}=1$) and $\Lambda_S$ (for $S_{LR}=1$) from $R_t$, derived with the acceptance-ratio method (Section~\ref{sec:AR}), per PDF set.}\label{tab:pdf}
\begin{tabular}{lccccccc}
\toprule
 & & \multicolumn{3}{c}{$\Lambda_V$ [TeV]} & \multicolumn{3}{c}{$\Lambda_S$ [TeV]} \\ \cmidrule(lr){3-5}\cmidrule(lr){6-8}
PDF set & $R_t^{\rm SM}$ range & Nominal & CL$_s$ & Expected & Nominal & CL$_s$ & Expected \\
\midrule
ABMP16 & 1.779--1.801 & no bound & 2.53 & 2.01 & no bound & 1.16 & 0.92 \\
ATLAS epWZ16 & 1.671--1.703 & 2.94 & 2.12 & 1.99 & 1.35 & 0.97 & 0.92 \\
ATLAS epWZtop18 & 1.660--1.679 & 2.47 & 2.09 & 2.02 & 1.14 & 0.96 & 0.93 \\
ATLAS epWZVjet20 & 1.660--1.690 & 2.53 & 2.08 & 2.00 & 1.16 & 0.96 & 0.92 \\
ATLASpdf21 & 1.617--1.669 & 1.99 & 1.88 & 1.94 & 0.92 & 0.87 & 0.89 \\
CT18 & 1.664--1.742 & 2.66 & 1.96 & 1.85 & 1.22 & 0.90 & 0.85 \\
MSHT2020 & 1.656--1.692 & 2.46 & 2.05 & 1.99 & 1.13 & 0.95 & 0.91 \\
NNPDF3.0 & 1.625--1.685 & 2.05 & 1.89 & 1.91 & 0.95 & 0.87 & 0.88 \\
NNPDF3.1 & 1.681--1.708 & 3.83 & 2.17 & 2.01 & 1.76 & 1.00 & 0.92 \\
NNPDF4.0 & 1.672--1.686 & 2.77 & 2.14 & 2.03 & 1.28 & 0.98 & 0.93 \\
PDF4LHC21 & 1.663--1.691 & 2.60 & 2.09 & 2.01 & 1.20 & 0.96 & 0.92 \\
\bottomrule
\end{tabular}
\end{table}

\section{The published ratio $R_t(p_T)$}\label{app:tablet}
The published ratio $R_t(p_T)$ (Table~20 and Fig.~12 of Ref.~\cite{ATLAS2026}) is not the ratio of the published cross-sections (Tables~16 and 17 of Ref.~\cite{ATLAS2026}), as shown in Table~\ref{tab:ratio} below. The published values follow Powheg+Pythia8 within 1.9\%, with $\chi^2=0.117$ for 8 bins with statistical errors alone. Background-subtracted detector-level yields follow the ratio of the cross-sections. We therefore use the latter as nominal, with the published ratio covariance, and quote the published ratio as a variation. Integrated over 0--500 GeV, the ratio of the cross-sections gives 1.612, and the 2024 measurement gives $1.636\pm0.036$. The origin of the difference is not known to us.

\begin{table}[H]
\centering\footnotesize
\caption{The two versions of $R_t(p_T)$: the ratio published by ATLAS (Table~20 of Ref.~\cite{ATLAS2026}) and the ratio of the published $tj$ and $\bar tj$ cross-sections (Tables~16 and 17 of Ref.~\cite{ATLAS2026}), with the uncertainty of the ratio from the published covariance, the NNLO prediction, each version divided by a prediction and the ratio of the background-subtracted detector-level yields divided by the MC.}\label{tab:ratio}
\begin{tabular}{lcccccccc}
\toprule
$p_T$ bin [GeV] & 0--45 & 45--65 & 65--95 & 95--135 & 135--175 & 175--215 & 215--275 & 275--500 \\
\midrule
Table 20 (published ratio) & 1.573 & 1.633 & 1.683 & 1.766 & 1.857 & 1.964 & 2.056 & 2.259 \\
Tables 16/17 (ratio of the published cross-sections) & 1.488 & 1.562 & 1.740 & 1.696 & 1.710 & 1.868 & 1.957 & 1.784 \\
Total error (ratio covariance) & 0.168 & 0.077 & 0.075 & 0.114 & 0.260 & 0.235 & 0.299 & 0.677 \\
MCFM NNLO & 1.587 & 1.633 & 1.693 & 1.776 & 1.872 & 1.917 & 2.000 & 2.114 \\
Table 20 / Powheg+Pythia8 & 0.995 & 1.000 & 0.997 & 0.998 & 1.002 & 1.010 & 1.015 & 1.019 \\
Tables 16/17 / NNPDF3.0 & 0.941 & 0.956 & 1.031 & 0.959 & 0.923 & 0.960 & 0.967 & 0.805 \\
Detector level / MC & 0.959 & 0.958 & 1.023 & 0.958 & 0.937 & 0.947 & 0.943 & 0.811 \\
\bottomrule
\end{tabular}
\end{table}

\section{Stress tests of the dedicated analysis}\label{app:stress}
The dedicated selections (Table~\ref{tab:optcuts}) keep only very energetic events, with top quarks above 600--800 GeV and $m(tj)$ above 2.25--2.5 TeV, where our parametrised detector simulation is least reliable. In particular, it uses a $b$-tagging efficiency of 60\% and fixed mistag rates at all $p_T$, whereas in a real detector the $b$-tagging efficiency decreases and the mistag rate of light jets increases for $p_T\gsim1$ TeV. 
Moreover, the dedicated selection does not include the multijet background, in which a jet is misidentified as a lepton. To estimate how much these simplifications could affect our projections, we recompute the expected bound at the optimal cuts with each of the following effects imposed ``by hand'' (the corresponding bounds are given in Table~\ref{tab:stress}): 
\begin{itemize}
\item a lower $b$-tagging efficiency at high $p_T$, 40\% or 30\% instead of 60\%, which reduces the signal and the backgrounds with a genuine $b$ quark (SM $t$-channel, $t\bar t$ and $tW$) by the same factor;
\item a ten times larger $W$+jets background, as from a higher mistag rate;
\item a multijet background as large as all the other backgrounds together, with a 100\% uncertainty;
\item a signal reduced by half, e.g., from a lower lepton efficiency or from losses in boosted top-quark decays, in which the lepton is close to the $b$-jet;
\item all backgrounds three times larger.
\end{itemize}
We see from Table~\ref{tab:stress} that the bound decreases by 6--20\% for the vector operator (to 6.2--7.2 TeV) and by 6--25\% for the scalar one (to 2.6--3.2 TeV), the largest effect being that of the multijet background.

Two further checks concern the limited number of simulated events. First, the selected background corresponds to 163 effective simulated events for the vector selection and 277 for the scalar one, where the effective number $(\sum_i w_i)^2/\sum_i w_i^2$ accounts for the event weights $w_i$. The optimisation requires at least 25, and requiring at least 50 or 100 leaves the bounds unchanged. Second, a single simulated $tW$ event with a large weight has a reconstructed $p_T(t)$ of 500--600 GeV, just below the threshold of the vector selection, $p_T(t)>600$ GeV. It is outside both nominal selections and does not affect the bounds, but it enters selections with a slightly lower $p_T(t)$ threshold and, in the split-half test of Section~\ref{sec:opt}, one of the two halves, which is why we quote there the median over the 12 splits.

\begin{table}[H]
\centering\small
\caption{Expected bounds of the dedicated analysis at the optimal cuts, with the effects described in the text imposed by hand.}\label{tab:stress}
\begin{tabular}{lcc}
\toprule
Stress test at the optimal cuts & Expected $\Lambda_V$ [TeV] & Expected $\Lambda_S$ [TeV] \\
\midrule
Nominal & 7.8 & 3.4 \\
$b$-tag efficiency 40\% at high $p_T$ instead of 60\% & 7.2 & 3.2 \\
$b$-tag efficiency 30\% at high $p_T$ & 6.9 & 3.1 \\
$W$+jets $\times10$ (mistag at high $p_T$) & 7.0 & 2.8 \\
Multijet background equal to all other backgrounds & 6.2 & 2.6 \\
Signal $\times0.5$ (lepton efficiency, boosted-top losses) & 6.5 & 2.9 \\
All backgrounds $\times3$ & 6.8 & 3.0 \\
\bottomrule
\end{tabular}
\end{table}

\section{Sensitivity to all $tqqq$ operators that contribute to $pp \to tj, \bar t j$}\label{app:allopts}
In Tables~\ref{tab:allvec1}--\ref{tab:allscal} we list the bounds on the scale of each of the operators in 
Eqs.~\eqref{eq:O1}--\eqref{eq:O11} that contribute to $pp\to tj,\bar tj$ for a unit coefficient, i.e., 
$\mathcal L_{\rm NP}=(1/\Lambda^2)(\mathcal O+{\rm h.c.})$, so that the operators with 
two identical currents, i.e., $\mathcal{O}_{qq}^{(1,3)}$ and $\mathcal{O}_{uu}$, are written once 
(see discussion in Section \ref{sec:op}). 
The bounds are from all ATLAS observables (as in Figures~\ref{fig:summary} and~\ref{fig:summaryS}),  
where for all operators the projected sensitivities from the dedicated analysis uses the 
selection which was optimized for $\mathcal{O}_{uu}^{3111}$ (see Table~\ref{tab:optcuts}). 

We note the following:
\begin{itemize} 
\item We find that a selection re-optimized for each operator would improve the expected bounds of the dedicated analysis only slightly: by less than 0.5\% for the vector operators, except $\mathcal{O}_{qd}^{(1,8)}$ (5\%), and by 1--4\% for the scalar ones. 
\item The bounds are strongest for $\mathcal{O}_{qq}^{(1,3)}$, which contain the $uu\to tu$ structure together with additional $ud\to td$ terms with left-handed quarks.
\item The color-octet operators, except $\mathcal{O}_{quqd}^{(8)\,1311}$, have the same kinematics as their colour-singlet partners and a rate smaller by exactly the colour factor $2/9$, so that their bounds are lower by $(2/9)^{1/4}\simeq0.69$. The operator $\mathcal{O}_{quqd}^{(8)\,1311}$, whose two terms interfere with a different color factor, was simulated separately. 
\item The bounds in Tables~\ref{tab:allvec1}--\ref{tab:allscal}, which are obtained with the full analysis, are close to what a simple scaling with the cross-section would give. In particular, since the selection and the background are the same for all operators, the bound depends only on the selected signal yield, $\varepsilon\,\sigma/\Lambda^4$, where $\sigma$ is the total ($tj+\bar tj$) cross-section for a unit coefficient and $\varepsilon$ the selection efficiency. Thus, assuming the same efficiency for all operators, 
we can estimate e.g., the projected bound from the dedicated selection on the scale $\Lambda$ of a given operator $\mathcal{O}$ from 
$\Lambda \simeq 7.8\,{\rm TeV}\times \left[\sigma(\mathcal{O})/\sigma(\mathcal{O}_{uu}^{3111})\right]^{1/4}$, 
where $7.8$ TeV and $\sigma(\mathcal{O}_{uu}^{3111})$ are the expected bound and cross-section of the operator $\mathcal{O}_{uu}^{3111}$. This gives, for example,  $\Lambda > 8.4$ and $9.7$ TeV for $\mathcal{O}_{qq}^{(1)\,3111}$ and $\mathcal{O}_{qq}^{(3)\,3111}$, 
$\Lambda > 6.2$ TeV for $\mathcal{O}_{ud}^{(1)\,3111}$ and $\Lambda > 3.6$ TeV for $\mathcal{O}_{quqd}^{(1)\,3111}$, against the values 
$\Lambda > 8.8, 10.1, 5.9$ and $3.4$ TeV reported in Tables~\ref{tab:allvec1} and~\ref{tab:allscal}, respectively. 
The estimate works because the bound depends only on the fourth root of the efficiency, and because all these operators are contact interactions whose partonic cross-sections grow with energy in the same way, $\hat\sigma\propto\hat s$, so that their spectra are similar and their efficiencies differ by at most a factor of 2.5 (0.4--1.2 times that of $\mathcal{O}_{uu}^{3111}$), i.e., an effect of at most 25\% in $\Lambda$. The remaining difference come mainly from two effects: the $uu\to tu$ channel, with two valence $u$ quarks, has a harder $m(tj)$ spectrum than $ud\to td$; and, for the same production kinematics, a left-handed top quark gives about 25--40\% more selected events than a right-handed one, because of the different angular distribution of its decay products. Thus, the efficiency is 1.0--1.2 times that of $\mathcal{O}_{uu}^{3111}$ for the operators with a left-handed top quark and a $uu\to tu$ term ($\mathcal{O}_{qq}^{(1,3)\,3111}$ and $\mathcal{O}_{qu}^{(1,8)\,3111}$), but 0.4--0.8 times that of $\mathcal{O}_{uu}^{3111}$ for those that produce the top quark only through $ud\to td$ (and $u\bar d\to t\bar d$, $d\bar d\to t\bar u$), whose bounds are 5--21\% below the estimate. The largest deviation is for $\mathcal{O}_{quqd}^{(1,8)\,1311}$, which has a right-handed top quark and only the $ud\to td$ channels.
\item As for the EFT validity of the bounds in Tables~\ref{tab:allvec1}--\ref{tab:allscal}, 
we recall that for an s-channel heavy mediator the bound is meaningful if the energies involved are below the scale of NP, i.e., 
$m(tj),m(\bar t j) < \Lambda$. On the other hand, for a $t$- or $u$-channel heavy mediator, 
the relevant momentum transfer is smaller than 
$m(tj)$, so that  $m(tj)<\Lambda$ is a conservative choice and not a requirement.
We find that for the vector color-singlet operators the bounds are well above the energies probed: keeping only the signal events with $m(tj)<\Lambda$ lowers the bound from $d\sigma/dp_T(t)$ by at most 3\% and that of the dedicated analysis by less than 1\%. For the vector color-octet operators, 6--21\% of the selected signal of the dedicated analysis has $m(tj)>\Lambda$, and the self-consistent bounds for an $s$-channel mediator are lower by 2--12\%. For the scalar operators, the bounds are closer to the energies probed:
with $m(tj) < \Lambda$ the bound from $d\sigma/dp_T(t)$ is lower by 10--15\% for the color singlets, and in the dedicated analysis with the selection of $\mathcal{O}_{uu}^{3111}$, 10--30\% of the selected signal of the colour singlets has $m(tj)>\Lambda$. For these, a selection re-optimized for each operator matters more for the validity than for the reach: it lowers this fraction to 4--21\%, giving bounds of 3.1--3.9 TeV with $m(tj) < \Lambda$. For the scalar color-octet operators, whose bounds are lower, most of the selected signal has 
$m(tj)>\Lambda$, so these bounds are valid only for $t$- or $u$-channel heavy mediators.
\end{itemize}

\begin{table}[H]
\centering\footnotesize\setlength{\tabcolsep}{4pt}
\caption{95\% CL observed (expected) bounds on $\Lambda$ [TeV], for the vector color-singlet operators. 
The terms with a top quark that each operator gives are:
$\mathcal{O}_{qq}^{(1)\,3111}$: $(\bar t_L\gamma^\mu u_L)(\bar u_L\gamma_\mu u_L)+(\bar t_L\gamma^\mu u_L)(\bar d_L\gamma_\mu d_L)$;
$\mathcal{O}_{qq}^{(3)\,3111}$: $(\bar t_L\gamma^\mu u_L)(\bar u_L\gamma_\mu u_L)-(\bar t_L\gamma^\mu u_L)(\bar d_L\gamma_\mu d_L)+2(\bar t_L\gamma^\mu d_L)(\bar d_L\gamma_\mu u_L)$;
$\mathcal{O}_{uu}^{3111}$: $(\bar t_R\gamma^\mu u_R)(\bar u_R\gamma_\mu u_R)$;
$\mathcal{O}_{qu}^{(1)\,3111}$: $(\bar t_L\gamma^\mu u_L)(\bar u_R\gamma_\mu u_R)$;
$\mathcal{O}_{qu}^{(1)\,1131}$: $(\bar t_R\gamma^\mu u_R)(\bar u_L\gamma_\mu u_L)+(\bar t_R\gamma^\mu u_R)(\bar d_L\gamma_\mu d_L)$;
$\mathcal{O}_{qd}^{(1)\,3111}$: $(\bar t_L\gamma^\mu u_L)(\bar d_R\gamma_\mu d_R)$;
$\mathcal{O}_{ud}^{(1)\,3111}$: $(\bar t_R\gamma^\mu u_R)(\bar d_R\gamma_\mu d_R)$.
The dedicated analysis (expected bounds only) uses the selection optimized for $\mathcal{O}_{uu}^{3111}$.}\label{tab:allvec1}
\begin{tabular}{lccccccc}
\toprule
Measurement & $\mathcal{O}_{qq}^{(1)\,3111}$ & $\mathcal{O}_{qq}^{(3)\,3111}$ & $\mathcal{O}_{uu}^{3111}$ & $\mathcal{O}_{qu}^{(1)\,3111}$ & $\mathcal{O}_{qu}^{(1)\,1131}$ & $\mathcal{O}_{qd}^{(1)\,3111}$ & $\mathcal{O}_{ud}^{(1)\,3111}$ \\
\midrule
2024: $\sigma(tj)$ & 1.8 (1.9) & 2.1 (2.2) & 1.6 (1.7) & 1.3 (1.4) & 1.5 (1.6) & 1.3 (1.3) & 1.3 (1.4) \\
2024: $R_t$ (CL$_s$) & 2.3 (2.2) & 2.7 (2.6) & 2.1 (2.0) & 1.4 (1.3) & 1.6 (1.5) & 1.3 (1.3) & 1.7 (1.6) \\
2026: $R_t(p_T)$ & 2.1 (2.1) & 2.6 (2.6) & 2.0 (2.0) & 1.1 (1.1) & 1.4 (1.4) & 0.9 (0.9) & 1.5 (1.5) \\
2026: $d\sigma/dp_T$, 275--500 GeV & 3.1 (3.0) & 3.5 (3.4) & 2.6 (2.6) & 2.3 (2.3) & 2.5 (2.5) & 2.1 (2.1) & 2.1 (2.1) \\
2026: $d\sigma/dp_T$, both charges & 3.6 (3.4) & 4.1 (3.9) & 3.1 (2.9) & 2.7 (2.6) & 2.9 (2.8) & 2.5 (2.4) & 2.4 (2.3) \\
2026: count above 500 GeV & 6.0 (5.7) & 7.0 (6.6) & 4.7 (4.5) & 4.3 (4.1) & 4.2 (4.0) & 3.9 (3.7) & 3.7 (3.5) \\
\midrule
Dedicated analysis (projection) & (8.8) & (10.1) & (7.8) & (6.4) & (6.4) & (5.2) & (5.9) \\
\bottomrule
\end{tabular}
\end{table}

\begin{table}[H]
\centering\footnotesize\setlength{\tabcolsep}{4pt}
\caption{Same as Table~\ref{tab:allvec1} for the vector color-octet operators, whose top terms are those of their color-singlet partners with $T^A$ in each bilinear ($\mathcal{O}_{qq}^{(1,3)}$ and $\mathcal{O}_{uu}$ have no independent octet partners). 
See also text.}\label{tab:allvec8}
\begin{tabular}{lcccc}
\toprule
Measurement & $\mathcal{O}_{qu}^{(8)\,3111}$ & $\mathcal{O}_{qu}^{(8)\,1131}$ & $\mathcal{O}_{qd}^{(8)\,3111}$ & $\mathcal{O}_{ud}^{(8)\,3111}$ \\
\midrule
2024: $\sigma(tj)$ & 0.9 (0.9) & 1.0 (1.1) & 0.9 (0.9) & 0.9 (1.0) \\
2024: $R_t$ (CL$_s$) & 1.0 (0.9) & 1.1 (1.0) & 0.9 (0.9) & 1.2 (1.1) \\
2026: $R_t(p_T)$ & 0.8 (0.8) & 1.0 (1.0) & 0.6 (0.6) & 1.1 (1.0) \\
2026: $d\sigma/dp_T$, 275--500 GeV & 1.6 (1.6) & 1.7 (1.7) & 1.5 (1.4) & 1.5 (1.4) \\
2026: $d\sigma/dp_T$, both charges & 1.9 (1.8) & 2.0 (1.9) & 1.7 (1.6) & 1.7 (1.6) \\
2026: count above 500 GeV & 3.0 (2.8) & 2.9 (2.7) & 2.7 (2.5) & 2.5 (2.4) \\
\midrule
Dedicated analysis (projection) & (4.4) & (4.4) & (3.5) & (4.0) \\
\bottomrule
\end{tabular}
\end{table}

\begin{table}[H]
\centering\footnotesize\setlength{\tabcolsep}{4pt}
\caption{Same as Table~\ref{tab:allvec1} for the scalar operators, whose terms with a top quark are:
$\mathcal{O}_{quqd}^{(1)\,3111}$: $(\bar t_L u_R)(\bar d_L d_R)$;
$\mathcal{O}_{quqd}^{(1)\,1311}$: $(\bar t_R u_L)(\bar d_R d_L)-(\bar t_R d_L)(\bar d_R u_L)$ (from the hermitian conjugate);
$\mathcal{O}_{quqd}^{(1)\,1131}$: $-(\bar t_L d_R)(\bar d_L u_R)$;
and for $\mathcal{O}_{quqd}^{(8)}$ the same with $T^A$ in each bilinear. 
See discussion above.}\label{tab:allscal}
\begin{tabular}{lcccccc}
\toprule
Measurement & $\mathcal{O}_{quqd}^{(1)\,3111}$ & $\mathcal{O}_{quqd}^{(1)\,1311}$ & $\mathcal{O}_{quqd}^{(1)\,1131}$ & $\mathcal{O}_{quqd}^{(8)\,3111}$ & $\mathcal{O}_{quqd}^{(8)\,1311}$ & $\mathcal{O}_{quqd}^{(8)\,1131}$ \\
\midrule
2024: $\sigma(tj)$ & 0.8 (0.8) & 1.0 (1.0) & 0.9 (0.9) & 0.5 (0.6) & 0.7 (0.7) & 0.6 (0.6) \\
2024: $R_t$ (CL$_s$) & 1.0 (0.9) & 1.1 (1.0) & 0.9 (0.9) & 0.7 (0.6) & 0.8 (0.8) & 0.6 (0.6) \\
2026: $R_t(p_T)$ & 1.2 (1.1) & 0.9 (0.9) & 0.5 (0.5) & 0.8 (0.8) & 0.7 (0.7) & 0.4 (0.4) \\
2026: $d\sigma/dp_T$, 275--500 GeV & 1.4 (1.4) & 1.6 (1.6) & 1.4 (1.4) & 1.0 (1.0) & 1.1 (1.1) & 1.0 (1.0) \\
2026: $d\sigma/dp_T$, both charges & 1.6 (1.6) & 1.9 (1.8) & 1.7 (1.6) & 1.1 (1.1) & 1.3 (1.3) & 1.2 (1.1) \\
2026: count above 500 GeV & 2.6 (2.4) & 2.6 (2.5) & 2.6 (2.5) & 1.8 (1.7) & 1.8 (1.8) & 1.8 (1.7) \\
\midrule
Dedicated analysis (projection) & (3.4) & (3.8) & (3.6) & (2.3) & (2.7) & (2.5) \\
\bottomrule
\end{tabular}
\end{table}

\bibliographystyle{hunsrt.bst}
\bibliography{mybib2}

\end{document}